\documentclass[%
 reprint,
superscriptaddress,
nofootinbib,
amsmath,amssymb,
aps,
prd,
]{revtex4-2}

\usepackage{graphicx}
\usepackage{dcolumn}
\usepackage{bm}
\usepackage{orcidlink}
\usepackage[caption=false]{subfig}
\usepackage{multirow}
\usepackage{bbold}
\usepackage[dvipsnames]{xcolor}
\usepackage{ulem}
\usepackage{amsmath}

\hypersetup{
	colorlinks=true,
	citecolor=NavyBlue,
	linkcolor=NavyBlue,
	urlcolor=NavyBlue,
}

\begin{document}

\title{Assessing the robustness of dark siren $H_0$ measurements: galaxy likelihood modelling and population dependent selection effects}
\author{Naomi Toribio\textsuperscript{\textdagger}}
\email{naomi@cbpf.br}
\author{Viviane Alfradique\orcidlink{0000-0002-5225-1923}%
\textsuperscript{\textdagger}}
\author{Clécio R. Bom\orcidlink{0000-0003-4383-2969}}
\author{Gabriel Teixeira\orcidlink{0000-0002-1594-208X}}
\author{André Santos\orcidlink{0000-0002-1420-3584}}
\affiliation{
 Centro Brasileiro de Pesquisas F\'isicas, Rua Dr. Xavier Sigaud 150, \\
 22290-180 Rio de Janeiro, RJ, Brazil
}%
\date{\today}

\begin{abstract}
Gravitational wave (GW) dark standard sirens provide an independent approach to measuring the Hubble constant ($H_0$) by statistically marginalizing over the potential host galaxies within the GW localization volume. The reliability of the resulting cosmological constraints can be limited by systematic effects arising from inaccurate modeling of galaxy information and the underlying binary black hole (BBH) population, potentially introducing biases or reducing the precision of $H_0$ measurements. In this work, we explore the impact of GW selection function mismodeling and different treatments of the joint electromagnetic (EM) likelihood for galaxy photometric redshifts (photo-$z$) and stellar masses (SM) on the inferred $H_0$ constraints. We analyze 20 independent realizations of 100 simulated BBH events, assuming sensitivities representative of the LIGO-Virgo O4 observing run. The analysis focuses on well-localized events with 90\% sky localization credible regions smaller than $10\,{\rm deg}^2$, using galaxy catalogs derived from the \texttt{Magneticum} cosmological simulation. We explore different BBH mass distributions and merger rate evolution models, considering both equal and SM host galaxy weighting. To explore the effects of electromagnetic measurement uncertainties, we also construct an empirical joint photo-$z$-SM error model calibrated using DESI DR1 data, accounting for correlations and non-Gaussian features. Our results show that Gaussian photo-$z$ uncertainties degrade the precision of $H_0$ by factors of approximately 1.55-1.91 for equal weighting and 1.17-2.21 for SM weighting, relative to perfectly measured redshifts. Approximating the empirical joint error distribution with a bivariate Gaussian increases the posterior uncertainty by approximately 20\% and shifts the mean posterior peak by 1.82 km/s/Mpc. Incorrect assumptions about the BBH mass distribution change the $H_0$ uncertainty by at most $\sim9\%$, but can shift the posterior peak by an amount comparable to the statistical uncertainty of the fiducial analysis. In contrast, mismodeling the merger rate evolution increases the $H_0$ uncertainty by up to $\sim48\%$ under equal weighting, compared to only $\sim3\%$ with SM weighting. Overall, our results show that photo-$z$ uncertainties are the dominant source of precision degradation, while the impact of BBH population mismodeling depends strongly on the adopted host galaxy weighting.
\end{abstract}

\maketitle
\begingroup
\renewcommand{\thefootnote}{\textdagger}
\footnotetext{These authors contributed equally to this work.}
\endgroup

\section{\label{sec:intro}Introduction}
The first direct detection of GWs from a BBH merger by the LIGO Collaboration \cite{GW150914} marked the beginning of GW astronomy, opening a new observational window on the Universe. As first proposed by \citet{schutz}, GW signals from compact binary coalescences provide a direct measurement of the luminosity distance to their sources. When combined with source redshift information, these standard sirens offer a powerful probe of the cosmic expansion history, enabling an independent measurement of the Hubble constant without relying on the traditional cosmic distance ladder \cite{riess2021,Breuval2024}. The method used to obtain the source redshift distinguishes two classes of standard sirens. If an EM counterpart is detected, it can enable the identification of the host galaxy; such events are known as bright sirens. GW170817 remains the only GW event with a confirmed EM counterpart \cite{Coulter1556,marcelle17,valenti,tanvir}. In contrast, when no EM counterpart is identified, the host galaxy generally cannot be identified directly, and the event is called a dark siren. As dark sirens represent most GW detections, they play a central role in GW measurements of the Hubble constant.

Several alternative approaches have been proposed to overcome the lack of an identified host galaxy. The spectral siren method uses GW data alone to break the degeneracy between luminosity distance and redshift by exploiting astrophysical features of the compact binary population, such as the intrinsic mass spectrum \cite{Ezquiaga2021,Ezquiaga2022,Borghi2024}. Other approaches include cross-correlating the large scale distributions of galaxies and GW events \cite{mukherjee2021accurate,Mukherjee2024,Ferri2025}, and searching for active galactic nucleus (AGN) flares potentially associated with BBH mergers \cite{bom2024standardAGN,palmese2021ligo}. This work focuses on the statistical dark siren approach, in which the source redshift is inferred by marginalizing over the population of galaxies consistent with the three-dimensional GW localization. The first statistical dark siren measurement yielded $H_0 = 75^{+40}_{-32}$ km/s/Mpc, using the Dark Energy Survey (DES) galaxies for the event GW170814 \cite{SoaresSantos2019}, while the LIGO–Virgo–KAGRA (LVK) Collaboration analysis of GWTC-5.0 combined 235 dark sirens with galaxy information from the DES Year 6 Gold catalog, obtaining $H_0=71.1^{+12.9}_{-12.1}$ km/s/Mpc under the \textsc{FullPop 3 Peaks} mass model, corresponding to a relative uncertainty of approximately $18\%$ \cite{gwtc5_cosmo}. Forecasts for upcoming observing runs of the LVK network, including the fifth observing run (O5), as well as for next-generation ground-based detectors such as the Einstein Telescope \cite{abernathy2011einstein} and Cosmic Explorer \cite{evans2021horizon}, suggest that statistical dark sirens could achieve a precision of about 1\% on $H_0$ within this decade \cite{Borghi2024,Zhu2023,pedrotti2025cosmology}. Achieving this level of precision, however, requires careful control of systematic uncertainties associated with galaxy catalog completeness \cite{Alfradique2025,VanWyngarden2025}, photometric redshift uncertainties \cite{Turski2023,Cross2025}, GW likelihood modeling, and selection effects \cite{Zhu2023}.

Most dark siren analyses rely on photo-$z$ to construct a sufficiently complete catalog of potential host galaxies \cite{Palmese2023,bom2024,alfradique2024, Zhou2020}. Unlike spectroscopic measurements, photo-$z$ estimates are subject to substantial uncertainties and can exhibit non-Gaussian distributions and catastrophic outliers \cite{Schmidt2020}. These features can modify the inferred redshift distribution of potential host galaxies and may affect the cosmological inference if they are not properly modeled \cite{Turski2023}. Borghi et al. \cite{Borghi2024} showed, using simulated data, that errors in photo-$z$ can result in constraints 3 to 9 times weaker on $H_0$, using O4- and O5-like sensitivity curves, respectively. Other studies, however, have found that the impact of redshift uncertainties can remain subdominant for current GW observations, depending on the analysis setup \cite{Turski2023,Cross2025}. Therefore, as GW catalogs grow and statistical uncertainties decrease, increasingly accurate photo-$z$ measurements and uncertainty calibration will be required to ensure that redshift uncertainties do not become a limiting systematic.

In addition to the accuracy of photometric redshifts, the completeness of the galaxy catalog is another important factor in statistical dark siren analysis. Missing potential host galaxies can alter the inferred redshift distribution of the host population and bias the recovered value of $H_0$, particularly when the incompleteness depends on galaxy properties that are correlated with the probability of hosting the GW source \cite{Perna2024,Turski2023}. Borghi et al. \cite{Borghi2026} showed that the bias in $H_0$ introduced by catalog incompleteness depends on both the catalog completeness level and the adopted SM weighting. At a catalog completeness of approximately $20\%$, assuming equal weighting instead of SM weighting led to biases of approximately $10$ km/s/Mpc. At higher levels of incompleteness, incorrect host galaxy weighting produced significant biases. Nevertheless, their analysis showed that a precision of $\sim2\%$ on $H_0$ remains achievable even with 50\% catalog completeness. Several studies have explored strategies to mitigate biases introduced by catalog incompleteness. VanWyngarden et al. \cite{VanWyngarden2025} showed that restricting the analysis to sufficiently bright galaxies can avoid significant biases in $H_0$ under specific conditions, while Naveed et al. \cite{Naveed2026} investigated how combining bright galaxies with other tracers at high redshift, such as galaxy clusters or HI intensity mapping, could help control incompleteness-induced biases.

The modeling of the GW host galaxy probability can also introduce systematic errors in $H_0$ measurements. Perna et al. \cite{Perna2024} found that mismodeling the dependence of the host probability on galaxy luminosity or redshift can bias $H_0$, with the effect depending on the number of events, luminosity distance, and the assumed BBH merger rate. Similarly, Hanselman et al. \cite{Hanselman2025} investigated the impact of incorrect assumptions about galaxy redshift distributions and host galaxy weighting on $H_0$ inference and found that correlations with galaxy properties, such as SM and star formation rate, and large scale structure can help mitigate the resulting biases. On the other hand, Alfradique et al. \cite{Alfradique2025} found no significant bias from using SM to weight galaxies for their simulated events when considering well-localized ones (localization area smaller than $100 \mathrm{deg}^2$ or less), although the choice of weighting affected the statistical precision. Other potential systematic effects may also arise from the modeling of GW signal waveforms. Kunert et al. \cite{Kunert2024} compared four different waveform models to analyze synthetic BBH populations and found that the resulting systematic bias was below the statistical uncertainty, suggesting that waveform modeling is currently subdominant for the considered dark siren analyses. In addition to these sources of uncertainty, the GW observations themselves are subject to selection effects, which introduce a further dependence on the assumed BBH population \cite{LorenzoMedina2025}.

GW detectors are more likely to observe some BBH mergers than others, so cosmological analyses must correct for this detection bias using an assumed model of the BBH population. If this population model differs from the true one, the resulting selection correction may bias the inferred $H_0$, particularly for dark sirens, where redshift information is inferred statistically \cite{Zhu2023}. Although previous studies have demonstrated that BBH population assumptions can affect cosmological measurements through selection effects, the quantitative impact of population mismodeling on dark siren measurements of $H_0$ has not yet been systematically investigated, especially assumptions about the BBH mass distribution and merger rate evolution. This issue becomes increasingly relevant as future GW observations improve the statistical precision on $H_0$, potentially making such systematic biases comparable to the expected statistical uncertainty.

In this work, we investigate the impact of galaxy measurement uncertainty modeling and BBH population mismodeling on statistical dark siren measurements of $H_0$. First, we analysed how photo-$z$ and SM measurement uncertainties, including their correlations and non-Gaussian features, affect the inferred $H_0$ constraints, using an empirical joint error model calibrated with DESI DR1 data. We then investigate the effects of incorrect assumptions about the BBH mass distribution and merger rate evolution on the inferred $H_0$ posterior, including their impact on the selection correction. Using simulated GW events and galaxy catalogs derived from the \texttt{\small Magneticum} simulation, we explore these effects under different host galaxy weighting schemes and GW sky localization requirements. These comparisons allow us to assess the relative importance of the modeling assumptions considered for the precision and accuracy of dark siren measurements of $H_0$. An important distinction between this work and previous studies of galaxy redshift uncertainties is that we explicitly account for their statistical dependence on the galaxy properties used to assign host probabilities. When stellar mass enters the host weighting prescription, the relevant quantity for cosmological inference is not simply the marginal redshift distribution, but a mass-weighted projection of the joint redshift–stellar mass distribution. Consequently, correlations and non-Gaussian features in the joint distribution can affect the effective host-redshift distribution even when the marginal measurement errors are individually well calibrated. In Section~\ref{sec:method}, we present the adopted dark siren methodology. In Section~\ref{sec:mocksec}, we describe the simulated GW events, the galaxy catalog, and the construction of the photo-$z$ and SM error model. We discuss our results in Sec.~\ref{sec:results} and summarize our conclusions in Sec.~\ref{sec:conclusion}.

\section{Dark siren Bayesian analysis}\label{sec:method}

Consider a set of $N_{\rm GW}$ GW events, let 
$d_{\rm GW}^{i} = \{\hat{d}^{\rm GW}_{L}, \hat{\Omega}^{\rm GW}\}$, denote the observed data of the $i$-th event, where $\hat d_{L}^{\rm GW}$ and $\hat\Omega^{\rm GW}$ denote the measured luminosity distance and sky localization, respectively. The Hubble constant can be inferred within a hierarchical Bayesian framework \cite{Mandel2019, Vitale2020}. Although additional cosmological information can be extracted from the intrinsic mass distribution of compact binaries (spectral sirens; \citealt{Ezquiaga2021,Ezquiaga2022,Borghi2024}) and from mass-spin correlations (spinning spectral sirens; \citealt{Tong2025}), we do not explicitly exploit these population-based constraints in our analysis. Instead, we neglect the dependence on the remaining source parameters measured by the GW signal, such as the component masses and spins, binary inclination, polarization angle, and other extrinsic parameters. This approximation assumes that the underlying population distributions of these parameters are consistent with the priors adopted in the GW parameter estimation. The BBH mass distribution is nevertheless accounted for in the GW selection function. Within this framework, the $H_0$ posterior distribution can be obtained from an inhomogeneous Poisson likelihood describing the population of detectable GW sources. After marginalizing over the expected number of detections $N\left(H_0\right)$, for a given value of $H_0$, the $H_0$ posterior can be written as \cite{Gair2023}
{\small
\begin{eqnarray}
  p(H_0|d_{\rm GW}) \propto p\left(H_0\right) \prod_{i=1}^{N_{\rm GW}}\mathcal{L}\left(d^{i}_{\rm GW}|H_0\right) \propto \frac{p\left(H_0\right)}{\beta\left(H_0\right)^{N_{\rm GW}}}\nonumber\\
  \prod_{i=1}^{N_{\rm GW}}
  \int dzd\Omega p_{\rm{CBC}}\left(z, \Omega\right)\mathcal{L}_{\rm{GW}}\left(d_{\rm GW}^{i}|d_{L}\left(z,H_0\right), \Omega\right)
\label{GWlike}
\end{eqnarray}}
where
\begin{eqnarray}
    \beta\left(H_0\right) = \int dz d\Omega P_{\rm{GW, det}}\left(z,\Omega, H_0\right)p_{\rm{CBC}}\left(z, \Omega\right)
    \label{beta}
\end{eqnarray}
is the selection function, which corrects for the fact that only a subset of the underlying compact binary coalescence (CBC) population, $p_{\rm{CBC}}$, is detectable by the GW detector network. $P^{\rm{GW}}_{\rm{det}}$ is probability that a CBC located at redshift \textit{z} and sky position $\Omega$ is detected by a GW detector network. The term $p(H_0)$ is the $H_0$ prior, while $p_{\rm CBC}$ characterizes the underlying distribution of CBC sources in redshift and sky position. The GW likelihood $\mathcal L_{\rm GW}$ is the probability of the observed GW data, including $\hat d_L^{i}$ and $\hat\Omega^{i}$, for a source at $(z,\Omega)$ whose luminosity distance is $d_L(z,H_0)$. Following the prescription of \cite{bayestar}, the marginal GW likelihood is approximated as a Gaussian function of the luminosity distance:
\begin{align}
\label{gaussianlike}
&\mathcal L_{\rm GW} \left(d_{\rm GW}^{i}\mid d_L(z,H_0),\Omega_k\right)\simeq p_i(\Omega_k) \frac{\mathcal N_i(\Omega_k)}{\sqrt{2\pi}\,\sigma_{d_L,i}(\Omega_k)} \nonumber\\
&\times\exp\!\left(
-\frac{\left(d_L(z,H_0)-\mu_{d_L,i}(\Omega_k)\right)^2
}{2\sigma_{d_L,i}^2(\Omega_k)}
\right),
\end{align}
where $p_i(\Omega_k)$ is the position probability associated with the $k$th HEALPix pixel of the $i$th GW event, while
$\mu_{d_L,i}(\Omega_k)$ and $\sigma_{d_L,i}(\Omega_k)$ denote the mean and standard deviation of the luminosity distance, respectively. The quantity $\mathcal N_i(\Omega_k)$ is the normalization factor of the distance distribution, and $\Omega_k$ denotes the solid angle of the $k$th HEALPix pixel. For each candidate host galaxy, the GW likelihood is evaluated only at the HEALPix pixel corresponding to the solid angle $\hat{\Omega}_{i}$ that contains the galaxy sky position.

\subsection{Host galaxy probability and merger rate models}

As in previous studies \citep{Gray2023, Mastrogiovanni2023, Borghi2024, Perna2024}, the CBC distribution $p_{\rm CBC}$ can be expressed as the product of the rate probability $p_{\rm rate}$ and the galaxy catalog probability $p_{\rm cat}$:
\begin{equation}
\label{pcbc}
p_{\rm CBC}(z,\Omega) =\frac{\displaystyle
\int d\mu_*\, p_{\rm rate}(z,\Omega,\mu_*) p_{\rm cat}(z,\Omega,\mu_*)}{\displaystyle \int d\Omega\,dz\,d\mu_*\, p_{\rm rate}(z,\Omega,\mu_*) p_{\rm cat}(z,\Omega,\mu_*)},
\end{equation}
where
\begin{equation}
\mu_*\equiv\log_{10}\!\left(\frac{M_*}{M_\odot}\right).
\end{equation}
The term $p_{\rm rate}$ specifies the relative probability that a galaxy with stellar mass $M_*$ at $(z,\Omega)$ hosts a GW event, whereas $p_{\rm cat}$ describes the distribution of galaxies and their properties in the catalog. We assume no preferred sky direction and therefore set $p_{\rm rate}(\Omega)=1$.

To separate galaxy weighting from merger rate evolution, we factorize the host probability as
\begin{equation}
\label{prate_factorized}
p_{\rm rate}(z,\Omega,\mu_*) \propto r_z(z)w(\mu_*),
\end{equation}
where $w(\mu_*)$ sets the relative weight assigned to galaxies of different SM, while $r_z(z)$ describes the redshift evolution of the per-galaxy merger rate. 

Population-synthesis studies have shown that the BBH merger rate per galaxy correlates with several intrinsic galaxy properties, including SM, star formation rate, metallicity, as well as combinations of these properties \cite{Neijssel2019,Artale2019a,Rauf2023}. In isolated binary evolution models, merging BBHs preferentially originate from metal-poor stellar progenitors. However, their delay times and the subsequent assembly of their host galaxies can lead to mergers in more massive, metal-rich systems \cite{Artale2019b,Santoliquido2022}. Motivated by these results, we assign host probabilities using a weighting function based on galaxy properties expected to trace the BBH merger rate. While this weighting could, in principle, depend on several physical properties or on observational proxies for those properties (e.g., K-band luminosity as a proxy for SM and B-band luminosity as a proxy for the star formation rate; \cite{Bell2003}), we restrict our analysis to SM. As a conservative baseline, we first adopt an equal-weight model,
\begin{equation}
\label{prate_equal}
w(\mu_*)=1,
\end{equation}
in which all galaxies are assigned the same host probability. We then compare this with a mass weighted prescription,
\begin{equation}
\label{prate_sm}
w(\mu_*)\propto M_*\propto10^{\mu_*},
\end{equation}
where the host probability is taken to be proportional to the galaxy SM.

Given the evidence from population synthesis simulations and observations \citep{2020MNRAS.495.1841A, bpop} that the compact binary merger rate evolves over cosmic time, we also consider models in which the host probability includes an additional redshift-dependent term,
\begin{equation}
\label{rate_evolution_factor}
r_z^{\tau}(z) \propto \frac{\mathcal R^{\tau}(z)}{1+z},
\end{equation}
where $\mathcal R^{\tau}(z)$ is the delayed BBH merger rate density in the source frame. The factor $(1+z)^{-1}$ accounts for cosmological time dilation when converting source-frame merger rates to detector-frame rates. For a redshift-independent per galaxy merger rate in the source frame, the corresponding detector-frame weighting is therefore proportional to $(1+z)^{-1}$.

To assess the sensitivity of the selection function $\beta(H_0)$ to the assumed source population, we combine equal or SM host weighting with the presence or absence of this additional rate evolution, yielding four prescriptions:
\begin{align}
p_{\rm rate}^{\rm equal}(z,\mu_*)&\propto\frac{1}{1+z}, &
p_{\rm rate}^{\rm SM}(z,\mu_*)&\propto\frac{10^{\mu_*}}{1+z},\nonumber\\
p_{\rm rate}^{\rm equal+\tau}(z,\mu_*)&\propto r_z^\tau(z), &
p_{\rm rate}^{\rm SM+\tau}(z,\mu_*)&\propto r_z^\tau(z)10^{\mu_*}.
\label{four_rate_models}
\end{align}
These prescriptions allow us to distinguish the effects of host galaxy weighting from those of additional merger rate evolution. However, these ingredients are not observationally independent, since different weighting schemes already induce different sky averaged redshift distributions through the evolution of the galaxy population \citep{Gray2023,Li_2026}. Thus, $r_z^\tau(z)$ represents an additional redshift-dependent modulation of the per galaxy merger rate beyond that already encoded by the weighted galaxy catalog.

The detector-frame redshift distribution associated with the delayed volumetric merger rate, denoted by $\psi_{\rm CBC}^{\tau}(z)$, is
\begin{equation}
\label{detector_rate}
\psi_{\rm CBC}^{\tau}(z)
\propto \frac{dV_c}{dz}r_z^{\tau}(z)
\propto \frac{1}{1+z}\frac{dV_c}{dz}\mathcal R^{\tau}(z),
\end{equation}
where $dV_c/dz$ is the differential comoving volume per unit redshift. Since the construction of $p_{\rm cat}$ already adopts the redshift prior $\pi(z)\propto dV_c/dz$ (see Eqs.~\ref{em_bayes} and \ref{pcat}), we include only $r_z^\tau(z)$ in $p_{\rm rate}$ to avoid double counting the comoving volume element.

We model $\mathcal R^\tau(z)$ using an exponential delay time distribution with characteristic timescale $\tau$ \citep{PhysRevD.105.023523},
\begin{equation}
\label{delayed_rate}
\mathcal R^{\tau}(z) \propto \frac{1}{\tau}
\int_z^{\infty}dz_f\,
\mathcal R_{\rm SFR}(z_f)
\left|\frac{dt}{dz_f}\right|
\exp\!\left[-\frac{t(z)-t(z_f)}{\tau}\right],
\end{equation}
where $\mathcal R_{\rm SFR}$ follows the phenomenological cosmic star formation rate model of \citet{Madau_2014}, and $\tau$ is the characteristic delay time between binary formation and merger.

\subsection{Galaxy catalog probability distribution}

The catalog contains measurements of the redshifts, sky positions, and SM of $N_{\rm gal}$ galaxies. Quantities with a hat denote measured or inferred values, whereas quantities without a hat denote the corresponding true physical values. We assume that the catalog is complete within the comoving volume considered in the analysis. Following \citet{Gair2023}, the catalog distribution can be written using the law of total probability as
\begin{align}
\label{eqpcat}
&p_{\rm cat} \left(z,\Omega,\mu_*\mid\{\hat z_{\rm gal}\},\{\hat\Omega_{\rm gal}\},\{\hat\mu_{*,\rm gal}\}\right)\nonumber\\
&\quad=\int d\{z_{\rm gal}\}\,d\{\Omega_{\rm gal}\}\,d\{\mu_{*,\rm gal}\}\,p_{\rm gal}\,p_{\rm EM}^{\rm mea},
\end{align}
where $p_{\rm gal}$ describes the discrete galaxy distribution and $p_{\rm EM}^{\rm mea}$ is the joint posterior distribution of the galaxy properties conditioned on their EM measurements.

For the $j$th galaxy, the EM data are denoted by
$d_{{\rm EM},j}=\{\hat z_{\rm gal}^{j},\hat\mu_{*,\rm gal}^{j},
\hat\Omega_{\rm gal}^{j}\}$. Assuming independent EM posteriors across galaxies, $p_{\rm EM}^{\rm mea}$ factorizes into the product of the individual galaxy posteriors $p_j(z,\mu_*,\Omega\mid d_{{\rm EM},j})$. Since galaxy sky positions are measured with negligible uncertainty for the purposes of this analysis, the sky position posterior is represented by a Dirac delta function ($\delta_{D}$), and the corresponding posterior distribution can be written as
\begin{equation}
p_j(z,\mu_*,\Omega\mid d_{{\rm EM},j}) =
p_j(z,\mu_*\mid\hat z_{\rm gal}^{j},\hat\mu_{*,\rm gal}^{j})
\delta_{\rm D}(\Omega-\hat\Omega_{\rm gal}^{j}).
\end{equation}
The joint posterior for the redshift and SM of the $j$th galaxy is then related to the EM measurement likelihood ($\mathcal{L}_{\rm EM}$) through Bayes' theorem,
\begin{equation}
\label{em_bayes}
p_j(z,\mu_*\mid\hat z_j,\hat\mu_{*,j})
= \frac{1}{\mathcal Z_j} \mathcal L_{\rm EM} (\hat z_j,\hat\mu_{*,j}\mid z,\mu_*)\pi(z,\mu_*),
\end{equation}
where the evidence is given by
\begin{equation}
\label{em_evidence}
\mathcal Z_j = \int dz\,d\mu_*\, \mathcal L_{\rm EM} (\hat z_j,\hat\mu_{*,j}\mid z,\mu_*)\pi(z,\mu_*).
\end{equation}
We adopt a prior uniform in comoving volume and uniform in $\mu_*$ over the SM range considered, $\pi(z,\mu_*) \propto \frac{dV_c(z)}{dz}\,\pi(\mu_*)$. Although the overall $H_0^{-3}$ dependence of the comoving volume element cancels through the normalisation $\mathcal Z_j$, a delay-time distribution specified in physical units can introduce an additional cosmological dependence through the redshift–cosmic time relation. In the present analysis, the redshift modulation associated with each delay-time prescription is evaluated at the fiducial cosmology and kept fixed while varying $H_0$. We therefore interpret these prescriptions as fixed, phenomenological redshift modulations of the host galaxy population. Under these assumptions, $p_{\rm CBC}(z,\Omega)$ has no explicit dependence on the inferred $H_0$.

The catalog distribution can then be written as the sum of the individual galaxy posterior distributions,
\begin{equation}
\label{pcat}
p_{\rm cat}(z,\Omega,\mu_*) = \frac{1}{N_{\rm gal}} \sum_{j=1}^{N_{\rm gal}} p_j(z,\mu_*\mid\hat z_j,\hat\mu_{*,j})
\delta_{\rm D}(\Omega-\hat\Omega_j).
\end{equation}

To make explicit how the EM information enters each host prescription, we define the effective redshift distribution $q_j(z)$ of the $j$th galaxy as
\begin{equation}
\label{effective_galaxy_redshift}
q_j(z) \equiv \int d\mu_*\, p_{\rm rate}(z,\hat\Omega_j,\mu_*)
p_j(z,\mu_*\mid\hat z_j,\hat\mu_{*,j}).
\end{equation}
With this definition, the CBC distribution (Eq.~\ref{pcbc}) can be rewritten as
\begin{equation}
\label{pcbc_q}
p_{\rm CBC}(z,\Omega) \propto \frac{1}{N_{\rm gal}} \sum_{j=1}^{N_{\rm gal}}
q_j(z)\, \delta_{\rm D}(\Omega-\hat\Omega_j).
\end{equation}

Using the factorization in Eq.~\eqref{prate_factorized}, the effective redshift distribution is
\begin{equation}
\label{q_factorized}
q_j(z) = r_z(z) \int d\mu_*\, w(\mu_*) p_j(z,\mu_*\mid\hat z_j,\hat\mu_{*,j}).
\end{equation}
For equal galaxy weighting, the integration over SM reduces Eq.~\eqref{effective_galaxy_redshift} to
\begin{equation}
\label{q_equal_general}
q_j^{\rm equal}(z) \propto r_z(z)p_j(z\mid\hat z_j,\hat\mu_{*,j}).
\end{equation}
If the redshift and SM likelihoods factorize and the mass likelihood is properly normalized, marginalizing over SM yields $p_j(z\mid\hat z_j)$. Thus, under the independence assumption, SM uncertainties do not affect the equal-weight analysis. However, the redshift-dependent factor $r_z(z)$ must still be included when merger rate evolution is modeled.

For SM weighting, instead,
\begin{equation}
\label{q_sm}
q_j^{\rm SM}(z) \propto r_z(z) \int d\mu_*\, 10^{\mu_*} p_j(z,\mu_*\mid\hat z_j,\hat\mu_{*,j}).
\end{equation}

Substituting Eqs.~\eqref{em_bayes}, \eqref{effective_galaxy_redshift}, and \eqref{pcbc_q} into Eq.~\eqref{GWlike}, the likelihood for the $i$th detected GW event becomes
\begin{widetext}
\begin{equation}
\label{single_event_likelihood}
\mathcal L(d_{\rm GW}^{i}\mid H_0)
\propto
\frac{
\displaystyle
\sum_{j=1}^{N_{\rm gal}}
\frac{1}{\mathcal Z_j}
\int dz\,d\mu_*\,
\mathcal L_{\rm GW}
\left(d_{\rm GW}^{i}\mid d_L(z,H_0),\hat\Omega_j\right)
p_{\rm rate}(z,\hat\Omega_j,\mu_*)
\mathcal L_{\rm EM}
(\hat z_j,\hat\mu_{*,j}\mid z,\mu_*)
\pi(\mu_*)\frac{dV_c(z)}{dz}
}{
\displaystyle
\sum_{j=1}^{N_{\rm gal}}
\frac{1}{\mathcal Z_j}
\int dz\,d\mu_*\,
P_{\rm GW,det}(z,\hat\Omega_j,H_0)
p_{\rm rate}(z,\hat\Omega_j,\mu_*)
\mathcal L_{\rm EM}
(\hat z_j,\hat\mu_{*,j}\mid z,\mu_*)
\pi(\mu_*)\frac{dV_c(z)}{dz}
},
\end{equation}
\end{widetext}
with its evaluation depending on the adopted model for $p_{\rm rate}$ (Eq.~\ref{four_rate_models}) and on the EM measurement likelihood $\mathcal{L}_{\rm EM}$, described in the following subsection.

\subsection{Electromagnetic uncertainty models}{\label{sec:EM_models}}

We organize the EM uncertainty models into an ideal baseline, a set of controlled Gaussian approximations, and an empirically calibrated non-Gaussian model. Specifically, we consider the following assumptions for the EM measurements:
\begin{enumerate}
\item Both the SM and photo-$z$ are assumed to be independent and perfectly measured; therefore, the term $p^{\rm mea}_{\rm EM}$ is represented by Dirac delta functions.

\item As a controlled intermediate approximation, we assume independent photo-$z$ and SM measurement errors and isolate the effect of photo-$z$ uncertainties by keeping the SM of each galaxy fixed at its true value. The photo-$z$ likelihood, $\mathcal{L}_{\rm EM}\left(\hat{z}^{j}_{\rm gal}|z^{j}_{\rm gal}\right)$, is modeled as a Gaussian distribution centered on the observed estimate, with
\begin{equation}
\sigma_z=\sigma_{z,0}(1+z),
\end{equation}
where $\sigma_{z,0}=\{0.01,0.02,0.05\}$. These values cover a range of photo-$z$ precision levels, from optimistic to conservative. The lower value is representative of the performance already achieved by surveys such as DES \cite{Myles2021}, while $\sigma_{z,0}=0.05$ provides a conservative benchmark consistent with the expected performance of wide-area photometric surveys such as Euclid \cite{EuclidDesprez2020} and the Vera C.\ Rubin Observatory \cite{Ivezic2019,Zhang2026Rubin}. The intermediate value, $\sigma_{z,0}=0.02$, is included to characterize the transition between these regimes.

\item The photo-$z$ and SM measurements are allowed to be correlated and their joint likelihood, $\mathcal{L}_{\rm EM}\left(\hat{z}^{j}_{\rm gal}, \hat{M}_{*,\rm gal}^{j}|z^{j}_{\rm gal},M_{*,\rm gal}^{j}\right)$, is modeled as a bivariate Gaussian distribution with
\begin{equation}
\sigma_z=\sigma_{z,0}(1+z),
\qquad
\sigma_{\mu_*}=\{0.10,\,0.20,\,0.25\}.
\end{equation}
The adopted SM uncertainties span the range commonly obtained from broad-band photometry. The value $\sigma_{\mu_*}=0.10$ represents an optimistic case associated with high quality photometry and well-constrained spectral energy distributions, for which uncertainties of approximately 0.1-0.15 are achievable \cite{Roediger2015,Mucesh2021}. The intermediate value $\sigma_{\mu_*}=0.20$ represents a typical uncertainty when the available photometric information is more limited, while $\sigma_{\mu_*}=0.25$ provides a conservative benchmark for lower-quality photometric data, for which uncertainties of approximately 0.2-0.3 are commonly found \cite{Mucesh2021,Paulino2022}. These values are therefore intended as representative uncertainty levels rather than as a universal error assigned to all observed galaxies.

We consider $\rho=\{0,\,0.3,\,0.6,\,0.9\}$, spanning independent, moderately correlated, strongly correlated, and nearly maximally correlated measurement errors. Since the correlation is expected to depend on galaxy properties and on the photometric inference method, the assumption of a constant $\rho$ is used only as a controlled stress test to determine the correlation strength at which the $H_0$ inference is significantly affected.

\item 
Finally, we replace the bivariate Gaussian likelihood with an empirical conditional error kernel calibrated using the DESI DR1 catalog galaxies \cite{DESI_DR1}. We take the DESI spectroscopic redshift as $z_{\rm ref}$ and the CIGALE SM estimate ($\mathrm{MASS\_CG}$) \cite{Boquien2019} from the DESI DR1 SM value-added catalog \cite{Siudek2024} as $\mu_{*,{\rm ref}}$. The estimates $\hat z$ and $\hat\mu_*$ are obtained out-of-fold using only extinction corrected $grzW1W2$ photometry from the DESI Legacy Imaging Surveys \cite{Dey2019}. We define the corresponding residuals as
\begin{equation}
    \Delta z = \hat{z} - z_{\rm ref},
    \qquad
    \Delta \mu_* = \hat{\mu}_* - \mu_{*,{\rm ref}}.
\end{equation}

The DESI DR1 sample is then reweighted in the $(z,\mu_*)$ plane to match the \texttt{\small Magneticum} galaxy population used in our simulations. The weighted residual pairs are used to estimate the conditional kernel $K_{\rm Mag}\left(\Delta z,\Delta\mu_* \mid z,\mu_*\right)$, which describes the joint distribution of the photo-$z$ and SM measurement errors for galaxies with a given redshift and SM.

The corresponding EM measurement likelihood is evaluated as
\begin{equation}
\mathcal{L}_{\rm EM}\left(\hat{z},\hat{\mu}_* \mid z,\mu_*\right) = K_{\rm Mag}\left(\hat{z}-z,\hat{\mu}_*-\mu_*\mid z,\mu_*\right).
\end{equation}
Unlike the bivariate Gaussian model, this empirical kernel can capture correlations that vary across the $(z,\mu_*)$ plane, as well as non-Gaussian features such as asymmetric tails, multimodality, and catastrophic outliers. We do not attempt to reproduce the depth of a specific survey; instead, the kernel provides an observationally motivated error model for a galaxy population matched to the \texttt{\small Magneticum} simulation.

Our approach constitutes a simplified population-level error model. More sophisticated methods use supervised machine learning, neural density estimation, or simulation-based inference to infer multivariate distributions of galaxy redshift and physical properties directly from photometric observations \cite{Mucesh2021,Hahn2024,Alsing2024,Thorp2024}. Here, rather than reconstructing an individual posterior from the photometric fluxes of each simulated galaxy, we transfer the joint error distribution measured from the reweighted calibration sample to the \texttt{\small Magneticum} population. This provides a transparent and computationally inexpensive framework for assessing how empirically correlated, non-Gaussian EM uncertainties propagate into the inferred $H_0$ posterior. The construction and validation of the empirical kernel are presented in Section~\ref{sec:mljoinedpdf}.
\end{enumerate}

\subsection{Analytical approximation for correlated galaxy uncertainties}\label{sec:analy_gaussian}
The impact of correlations between redshift and stellar mass uncertainties can be understood analytically in a simplified Gaussian limit. Consider a local approximation to the joint galaxy posterior $p_j(z,\mu_*)$ as a bivariate Gaussian with means $m_z$ and $m_\mu$, standard deviations $\sigma_z$ and $\sigma_\mu$, and correlation coefficient $\rho$. Neglecting truncation effects, additional redshift modulation factors, and the local variation of the covariance matrix, we consider a generalised stellar mass weighting prescription 
\begin{equation}
    w(\mu_*)\propto 10^{\alpha\mu_*},
\end{equation}
where $\alpha=0$ and $\alpha=1$ correspond to equal and SM weighting, respectively.

Using the conditional Gaussian distribution,
\begin{equation}
\small
p_j(\mu_*\mid z,\hat z_j,\hat\mu_{*,j})
=
\mathcal{N}\left(\mu_*; m_\mu+\rho\frac{\sigma_\mu}{\sigma_z}(z-m_z),
\sigma_\mu^2(1-\rho^2)
\right),
\end{equation}
where $\mathcal{N}(x;m,\sigma^2)$ denotes a Gaussian distribution evaluated at $x$, with mean $m$ and variance $\sigma^2$. The integration over SM in Eq.~\ref{q_sm} can be evaluated analytically, yielding
\begin{equation}
q^{\rm SM}_j(z)\propto \exp\left(a m_\mu+\frac{a^2\sigma_\mu^2}{2}\right)
\mathcal{N}\left( z;m_z+a\rho\sigma_z\sigma_\mu,\sigma_z^2\right),
\end{equation}
where $a=\alpha\ln 10$. Therefore, within this local Gaussian approximation, SM weighting shifts the mean of the effective redshift distribution by
\begin{equation}
\delta z=\alpha\ln(10)\rho\sigma_z\sigma_\mu,
\label{eq:delta_z}
\end{equation}
while leaving its variance unchanged. This result illustrates that correlations can affect the effective host-redshift distribution even when the marginal redshift uncertainty remains fixed. For positive correlations and positive stellar mass weighting exponents, the effective distribution is shifted towards higher redshifts.

At sufficiently low redshift, the relation $d_L\simeq cz/H_0$ suggests that such a shift can propagate into the cosmological inference. However, its net impact on $H_0$ depends on the combined distribution of candidate host galaxies, the GW likelihood, and the selection-function normalisation. This analytical expression provides a useful limiting case for interpreting the impact of correlated measurement uncertainties considered in this work.

\subsection{GW selection function}\label{sec:selectionFunction}
Following our previous work \citep{Alfradique2025}, we estimate the detection probability using a Monte Carlo approach based on simulated GW populations \citep{Gray2020,Gair2023}. This calculation requires averaging over the source parameters that influence the detectability of a GW event, including the component masses, binary inclination, polarization angle, and sky position. The detection probability can be written as
\begin{equation}
P_{\rm det}^{\rm GW}(z,H_0)=\frac{1}{N_{\rm GW}}\sum_{i=1}^{N_{\rm GW}} P_{\rm det}^{\rm GW}(d_{\rm GW}^{i},z,H_0),
\label{pGWDet}
\end{equation}
where $d_{\rm GW}^{i}$ denotes the data associated with a simulated GW event and $P_{\rm det}^{\rm GW}(d_{\rm GW}^{i},z,H_0)$ is equal to unity if the event satisfies the adopted detection criteria and zero otherwise. In practice, the detection probability corresponds to the fraction of simulated events that would be detected by the GW detector network at a given redshift and for a given value of $H_0$.

The Monte Carlo integration is performed using simulated BBH populations generated according to the assumptions described in Section~\ref{gwsimu}. To assess the impact of the assumed BBH population, we consider three alternative mass distributions: the \textsc{Power Law + Peak} \citep{Fishbach_2018,Talbot_2018}, \textsc{Power Law + Spline} \citep{gwtc3_population}, and \textsc{Power Law + Dip + Break} models \citep{Fishbach_2020,Farah_2022}. The \textsc{Power Law + Peak} model combines a declining power-law component with a Gaussian excess, which can phenomenologically describe the accumulation of BHs expected below the pair-instability mass gap due to pulsational pair-instability supernovae. The \textsc{Power Law + Spline} model is a semi-parametric extension of a truncated power law \cite{Abbott_2021}, in which the baseline distribution is modulated by a cubic-spline perturbation function. The spline is specified by a set of knots fixed uniformly in logarithmic primary-mass space, with free knot heights, allowing the data to recover multiple excesses or deficits without fixing their locations in advance. Finally, the \textsc{Power Law + Dip + Break} model explicitly searches for a separation between low- and high-mass compact object populations, motivated by the possible transition between neutron stars and black holes. It combines a broken power law with a variable-depth notch filter at the break, allowing the presence and depth of a potential mass gap to be inferred, and a high-mass low-pass filter that produces a smooth suppression at the upper end of the mass spectrum. Further details on these models can be found in Appendix~B.1 of \citet{gwtc3_population}, specifically Sections~B.1.b, B.1.c, and B.1.f for the \textsc{Power Law + Peak}, \textsc{Power Law + Spline}, and \textsc{Power Law + Dip + Break} models, respectively.

An event is classified as detectable if its network signal-to-noise ratio (SNR) exceeds 12, its measured luminosity distance is below $1600\,\mathrm{Mpc}$, and it satisfies the adopted sky localization requirement. To investigate the impact of this requirement on the final results, we consider two thresholds: $A_{90\%}<10\mathrm{deg}^{2}$ and $A_{90\%}<100\mathrm{deg}^{2}$, where $A_{90\%}$ denotes the sky area enclosing the 90\% credible region (CR). For each localization threshold, the resulting detection probability is evaluated over the full prior range of $H_0$ and interpolated to obtain a continuous function. 

\section{Mock data}\label{sec:mocksec}
\subsection{Magneticum galaxy catalog}

The mock galaxy catalogs used in this work are derived from the \texttt{\small Magneticum} simulation suite \citep{Hirschmann2014,Ragagnin2017}. \texttt{\small Magneticum} consists of a set of cosmological hydrodynamical simulations that model the evolution of dark matter and baryonic components within a $\Lambda$CDM universe. We employ the publicly available lightcone catalog \texttt{OneEightSky\_z0.45\_box2b\_hr} \footnote{\url{http://www.magneticum.org/simulations.html}}, which covers one eighth of the sky ($\sim5143\,{\rm deg}^{2}$) and extends to a maximum redshift of \textit{z} = 0.447. The lightcone is constructed from 13 independent redshift slices. Galaxies at redshifts below \textit{z} = 0.214 are taken from the Box2/hr simulation, while higher-redshift galaxies are extracted from Box2b/hr, with the transition slice containing contributions from both simulations. To reproduce the required survey volume, the simulation boxes are periodically replicated along each spatial direction. The resulting catalog contains more than $3\times10^{7}$ galaxies. 

The simulations assume a flat $\Lambda$CDM cosmology with $\Omega_m=0.272$, $\Omega_b=0.0456$, $\Omega_\Lambda=0.728$, $n_s=0.963$, $H_0=70.4\,{\rm km/s/Mpc}$, and $\sigma_8=0.809$. The catalog provides several intrinsic galaxy properties, including SM, star-formation rates, metallicities, and photometric magnitudes. Galaxy luminosities are computed using the stellar population synthesis model of \citet{Bruzual2003}, while observer-frame magnitudes include dust attenuation estimated from the simulated metal and neutral hydrogen distributions.

\subsection{GW simulations}\label{gwsimu}

The simulated dark siren events used in this work were generated following the methodology described in \cite{Alfradique2025}. Here, we summarize the main steps used to construct the simulated catalog and the aspects relevant to the present analysis. The catalog contains $10^{4}$ simulated GWs from the BBH mergers observed by the network LV detectors, assuming sensitivities representative of the O4 observing run \footnote{The detector noise curves assumed for the O4 configuration are available at \url{https://git.ligo.org/lscsoft/gwistat/-/tree/master/psd?ref_type=heads}}. We used the Python package \texttt{\small ligo.skymap}\footnote{\url{https://lscsoft.docs.ligo.org/ligo.skymap/}{https://lscsoft.docs.ligo.org/ligo.skymap/}}, which includes the \texttt{\small BAYESTAR} algorithm, to reconstruct the sky maps for all simulated GW signals in our catalog. The intrinsic BBH population was generated assuming the \textsc{Power Law + Peak} mass model, with its hyperparameters fixed to the best-fit values inferred from the GWTC-3 population analysis \cite{gwtc3_population}. For each simulated event, the GW sky map was cross-matched with the \texttt{\small Magneticum} galaxy catalog to identify the potential hosts. The Bayesian framework described in Section~\ref{sec:method} was then applied to infer the $H_0$ posterior under the set of observational scenarios explored here. 

The host galaxy of each simulated GW event was assigned by drawing a galaxy from the \texttt{\small Magneticum} catalog according to the probability $p_{\rm rate}$. As discussed in the previous subsections, this probability was assumed to be proportional to either the galaxy's SM or equally, i.e., $w \propto \{10^{\mu_{\star}}, 1\}$. The true three-dimensional position of the injected GW source, specified by its right ascension, declination, and redshift, was then set equal to that of the selected host galaxy. The corresponding GW signal was simulated using the frequency-domain \textsc{IMRPhenomD} waveform model. A matched-filter analysis was then performed to evaluate the SNR of each injection. Sources were classified as detections if the network SNR exceeded 12 and at least two individual detectors had an SNR greater than 4. For each detected source, the three-dimensional localization posterior was reconstructed using \texttt{\small BAYESTAR}. We further applied additional selection criteria to define the samples used in the dark siren analysis. We selected events with an observed luminosity distance $d_{L}<1600\,\rm{Mpc}$ and a network SNR greater than 12. These cuts were imposed on the observed rather than the injected luminosity distance, ensuring consistency with the hierarchical Bayesian likelihood and reducing the risk of selection-induced bias  \cite{Essick2024}. Additionally, we considered two subsets based on the localization cut, defined by $A_{90\%}<100, 10\,\rm{deg}^2$. 

Once the three-dimensional localization posterior had been reconstructed for each detected GW event, we cross-matched it with the \texttt{\small Magneticum} galaxy catalog to identify potential host galaxies. Although GW observations provide a luminosity distance posterior along each line-of-sight (LOS), galaxy surveys typically characterize extragalactic distances through redshift measurements. We therefore constructed an event specific galaxy subcatalog by selecting all galaxies within the 90\% CR sky localization and within a redshift interval consistent with the GW luminosity distance posterior. The boundaries of this interval were obtained by converting the 90\% luminosity distance credible interval (CI) into redshift using the limiting values of the adopted $H_0$ prior: the maximum and minimum values of $H_0$ defined the lower and upper redshift bounds, respectively.

\subsection{Empirical joint photo-$z$ and stellar mass likelihood}
\label{sec:mljoinedpdf}

In order to characterize the joint uncertainties in photo-$z$ and $\mu_{*}$, we use the DESI DR1 SM and emission-line value-added catalog \cite{DESI_DR1,Siudek2024}, adopting spectroscopic redshifts and CIGALE SM estimates \cite{Boquien2019} as reference values, $z_{\rm ref}$ and $\mu_{*,{\rm ref}}$. We construct a calibration sample by retaining unique primary targets with reliable spectroscopic redshifts and valid photometric measurements, restricted to $0<z_{\rm ref}<0.45$ and $8\leq\mu_{*,{\rm ref}}\leq12$. Photometric estimates of $z$ and $\mu_*$ are then obtained using two independent \texttt{HistGradientBoostingRegressor} models from \texttt{scikit-learn} \citep{Pedregosa2011}, trained exclusively on extinction-corrected Legacy Surveys $grzW1W2$ fluxes and their uncertainties. To ensure that the measurement residuals are evaluated on galaxies not used to train their respective models, we employ five-fold cross-validation, with folds stratified jointly in reference redshift and SM. Both regressors use a squared-error loss, a learning rate of 0.07, a maximum of 300 iterations and 63 leaf nodes, a minimum of 30 samples per leaf, and an $L_2$ regularization strength of 1.0.

Using the out-of-fold predictions, we remove systematic trends in the photometric estimates by subtracting the conditional median residuals as functions of $(z_{\rm ref},\mu_{*,{\rm ref}})$. These medians are modeled with quantile-gradient-boosting regressors (quantile 0.5), using a learning rate of 0.06, 180 iterations, at most 63 leaf nodes, at least 500 samples per leaf, and an $L_2$ regularization strength of 2.0. The corrections are cross-fitted over five spatially disjoint sky region folds: each galaxy is corrected by a model trained without its own sky region. We then characterize the remaining joint measurement errors using the paired photo-$z$ and SM residuals of the DESI calibration galaxies. At a given $(z,\mu_*)$, we find the $K$ nearest calibration galaxies with \texttt{scipy.spatial.cKDTree}, measuring distances in coordinates scaled by 0.05 in redshift and 0.25 in SM. Each neighbour receives a weight $w_i\propto\exp[-d_i^2/(2d_K^2)]$, where $d_K$ is the distance to the $K$-th neighbour. Sampling both residuals from the same neighbour retains their empirical dependence, asymmetry, and non-Gaussian tails. We examined $K=100,200,$ and $300$ in the calibration diagnostics. The comparison below uses $K=200$; the subsequent forward mock generation uses $K=125$, and the rate-aware inverse calculation uses $K=200$. The population prior in the inverse calculation is specified separately from this conditional error model.

\begin{figure*}
\includegraphics[width=\textwidth]{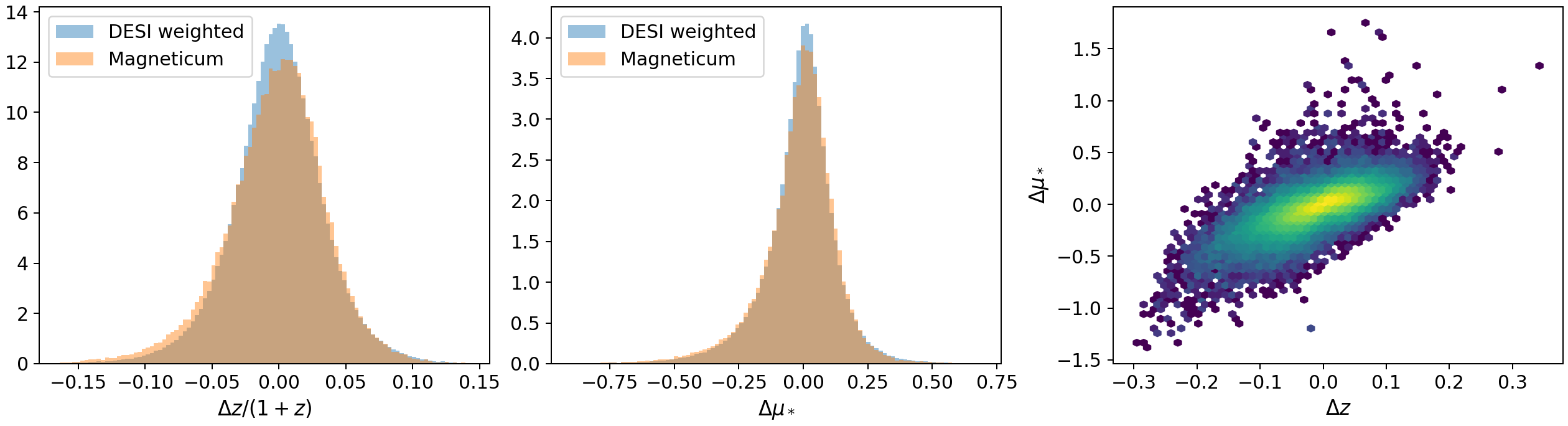}
\caption{DESI DR1 conditional error model evaluated on the \texttt{\small Magneticum} galaxy population. \textit{Left and middle panels}: Distributions of normalized photo-$z$ residuals, $\Delta z/(1+z)$, and SM residuals, $\Delta\mu_*$, respectively. \textit{Right panel}: Joint distribution of residuals generated for \texttt{\small Magneticum} galaxies.}
\label{fig:desi_transport}
\end{figure*}

The error model is evaluated on the galaxy population used in our analysis by generating mock photometric measurements for \texttt{\small Magneticum} galaxies. The DESI residual distributions are weighted to match the \texttt{\small Magneticum} population in $(z,\mu_*)$, while mock residuals are generated by sampling paired errors from our conditional error model with $K=200$. Figure~\ref{fig:desi_transport} compares the resulting distributions, showing broad agreement in the location and width of both residuals. The SM distributions show good agreement, while a modest difference remains near the photo-$z$ peak. The joint distribution of the generated residuals also retains the correlation between redshift and SM errors. Overall, these results indicate that our empirical error model provides a reasonable description of the marginal residual distributions for the \texttt{\small Magneticum} population. Although the reweighting procedure aligns the calibration and simulated galaxy populations in the redshift–stellar mass plane, photometric uncertainties may additionally depend on apparent magnitude, colour, SNR, and observational depth. Our empirical kernel should therefore be interpreted as an observationally motivated approximation to the error distribution of the simulated galaxy population, rather than as a complete forward model of a specific photometric survey.

\begin{figure*}
\includegraphics[width=\textwidth]{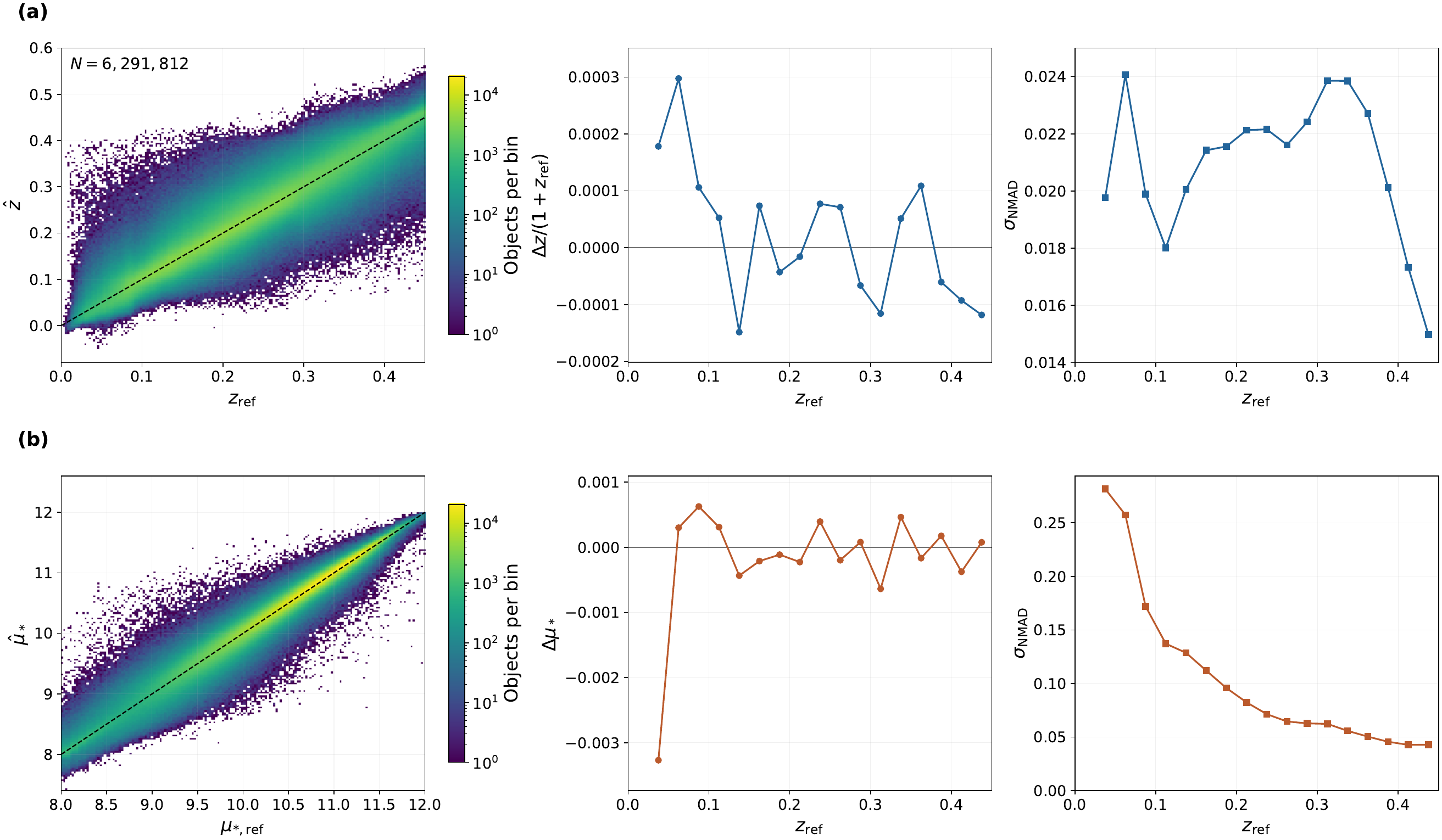}
\caption{DESI DR1 photo-$z$ and SM estimates with local residual centering. The upper (a) and lower (b) rows show the results for photo-$z$ and logarithmic SM, respectively. The left panels compare the photometric estimates with their reference values, with colors indicating the number of galaxies per bin and dashed lines representing equality. The middle panels show the median residuals, $\Delta z/(1+z_{\rm ref})$ and $\Delta\mu_*$, while the right panels present the corresponding normalized median absolute deviations, $\sigma_{\rm NMAD}$, as functions of reference redshift.}
\label{fig:desi_quality}
\end{figure*}

We adopt the spatially cross-fitted conditional centering described above to account for offsets that vary across the $(z_{\rm ref},\mu_{*,\rm ref})$ plane. Figure~\ref{fig:desi_quality} characterizes the resulting DESI DR1 estimates. The photometric estimates follow their reference values, and the median residuals remain close to zero across the displayed redshift bins. Over the full sample, the median $\Delta z/(1+z_{\rm ref})$ is $6.0\times10^{-6}$ and the median $\Delta\mu_*$ is $-2.4\times10^{-5}$. The overall $\sigma_{\rm NMAD}$ is 0.021 for photo-$z$ and 0.080 for SM. The photo-$z$ scatter varies modestly with redshift, whereas the SM scatter is substantially larger at low redshift and decreases towards higher redshift. Defining outliers by $|\Delta z|/(1+z_{\rm ref})>0.15$ or $|\Delta\mu_*|>0.5$, their respective fractions are 0.095\% and 0.82\%; 0.85\% of galaxies satisfy at least one of these criteria. The redshift dependence and non-Gaussian features of the measurement errors highlight the importance of realistic uncertainty modeling, as Gaussian approximations may not adequately capture these effects.

\section{Result and discussion}\label{sec:results}

In this section, we present the $H_0$ constraints obtained from our simulated dark siren samples. We first investigate the impact of photo-$z$ uncertainties on the precision and accuracy of the inferred $H_0$ constraints. We then examine the effects of selection function mismodeling arising from incorrect assumptions about the binary mass distribution or the merger rate evolution. The mock data are generated as described in Sec.~\ref{sec:mocksec}, and the statistical framework presented in Sec.~\ref{sec:method} is then applied to infer $H_0$. We consider two host galaxy weighting schemes, equal weighting and SM weighting ($\propto M_*$), and samples of well-localized GW events selected using two sky localization thresholds, $A_{90\%}<10$ and $100\,\mathrm{deg}^2$.

To account for statistical fluctuations between different realizations of the GW population, we generate 20 independent realizations for each scenario, each containing 100 dark sirens. We assess the precision of the combined $H_0$ posteriors and quantify systematic deviations from the fiducial cosmology of the \texttt{\small Magneticum} simulation, $H_0^{\rm fid}=70.4$ km/s/Mpc. Throughout the analysis, we adopt a uniform prior on $H_0$ over $[40,120]$ km/s/Mpc. We quantify the bias in the inferred $H_0$ as the mean difference between the peak of the combined posterior and the fiducial value across the independent realizations. Denoting by $\hat{H}_0^{(i)}$ the posterior peak obtained from the $i$-th realization, the bias is defined as
\begin{equation}
\label{biaseq}
\Delta H_0 =
\frac{1}{20}
\sum_{i=1}^{20}
\left(\hat{H}_0^{(i)}-H_0^{\rm fid}\right).
\end{equation}

\subsection{Impact of photo-$z$ PDF modeling}
\label{sec:photoz_results}

\subsubsection{Propagation of EM measurement uncertainties}
\label{sec:photoz_uncertainties}

We first investigate how different treatments of EM measurement uncertainties affect the precision and accuracy of the $H_0$ inference. To isolate these effects, throughout this subsection we fix $r_z(z)=1$ and vary only the host galaxy weighting and the EM measurement likelihood, $\mathcal L_{\rm EM}$. The equal- and SM-weighted analyses therefore adopt $p_{\rm rate}\propto1/\left(1+z\right)$ and $p_{\rm rate}\propto10^{\mu_*}/\left(1+z\right)$, respectively, without an additional redshift-dependent merger rate factor. We consider four scenarios introduced in Sec.~\ref{sec:method}: (1) perfectly known redshifts and SM; (2) Gaussian photo-$z$ uncertainties with perfectly measured SM; (3) correlated bivariate Gaussian uncertainties in photo-$z$ and SM; and (4) the empirically calibrated non-Gaussian joint error model. This comparison allows us to distinguish the effects of photo-$z$ uncertainties, SM measurement errors, their correlations, and non-Gaussian features on the inferred $H_0$ constraints. 

\begin{figure*}
    \centering
    \includegraphics[width=\linewidth]{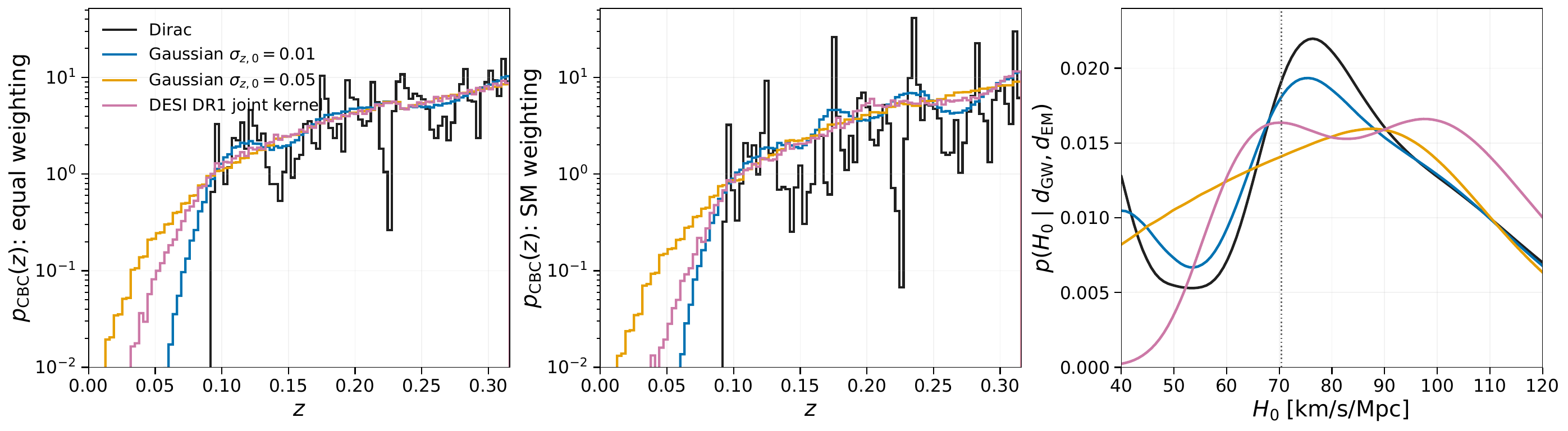}
    \caption{Impact of different photo-$z$ error models on the LOS redshift prior $p_{\rm CBC}$ and $H_0$ posterior for a particular DS event analyzed. The left and middle panels show the normalized $p_{\rm CBC}(z)$ for equal and SM host galaxy weighting, respectively, while the right panel shows the corresponding $H_0$ posterior obtained using SM weighting (middle panel). We compare perfectly measured redshifts (Dirac limit), Gaussian photo-$z$ errors with $\sigma_{z,0}=0.01$ and $0.05$, and the empirical joint photo-$z$-SM likelihood calibrated using DESI DR1 data. The vertical dashed line indicates the fiducial value $H_0=70.4$ km/s/Mpc.}    
    \label{fig:photoz_pcbc_pH0}
\end{figure*}

Figure~\ref{fig:photoz_pcbc_pH0} illustrates, for a particular dark siren event from our simulated sample, how different photo-$z$ PDF models affect the LOS redshift prior, $p_{\rm CBC}(z)$, under equal (left panel) and SM (middle panel) host galaxy weighting, and the resulting $H_0$ posterior (right panel). In the limit of perfectly measured redshifts, $p_{\rm CBC}(z)$ exhibits sharp peaks associated with the discrete galaxy distribution along the LOS. Introducing Gaussian photo-$z$ uncertainties smooths these structures and broadens the redshift distribution, with the effect becoming more pronounced as $\sigma_{z,0}$ increases from $0.01$ to $0.05$. The DESI DR1-calibrated joint photo-$z$-SM kernel retains distinct structure while producing a different distribution of redshift tails from either Gaussian model. For the event shown in Fig.~\ref{fig:photoz_pcbc_pH0}, the two broad maxima in the DESI $H_0$ posterior arise mainly from contributions to $p_{\rm CBC}(z)$ near $z\simeq0.22$ and $z\simeq0.30$. The host weighting effect also changes the relative heights of the structures near $z\simeq0.15$ and $z\simeq0.20$, rather than simply rescaling $p_{\rm CBC}(z)$.

\begin{figure}
    \includegraphics[width=0.5\textwidth]{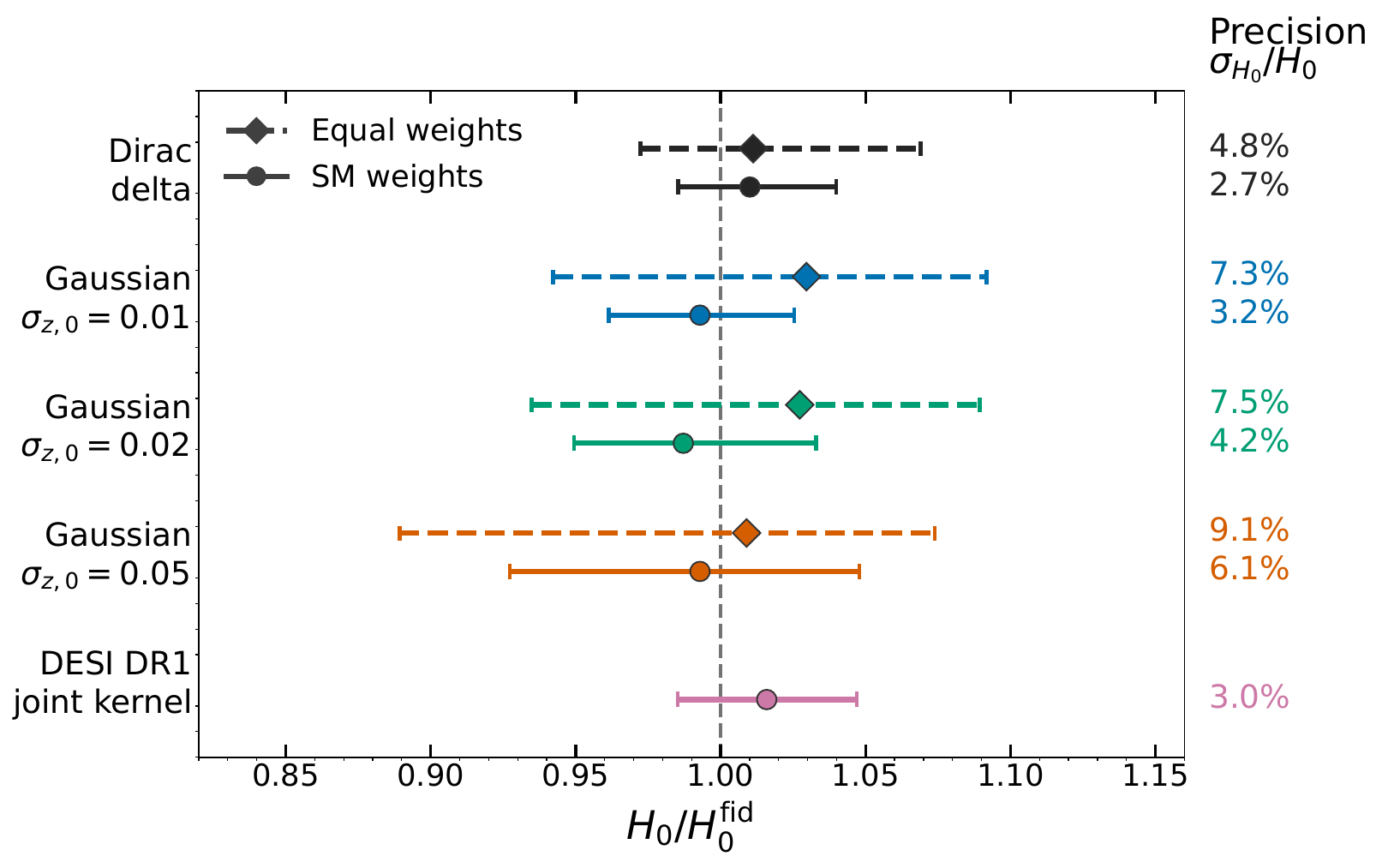}
    \caption{Hubble constant constraints from different photo-$z$ models, assuming perfectly measured SMs for the Dirac and Gaussian cases. Dashed lines (diamonds) and solid lines (circles) correspond to equal and SM host galaxy weighting, respectively. Points indicate the mean posterior peaks, with horizontal error bars representing the $68.3\%$ CI. The percentages shown on the right indicate the relative precision, $\sigma_{H_0}/H_0$. The vertical dashed line indicates the fiducial value $H_0^{\rm fid}=70.4$ km/s/Mpc. The results are summarized in Table~\ref{tab:photzeffect}.}
    \label{fig:H0_posterior_precision_table}
\end{figure}

\begin{figure*}
    \centering
    \subfloat[Equal weighting.]{
        \includegraphics[width=0.49\textwidth]{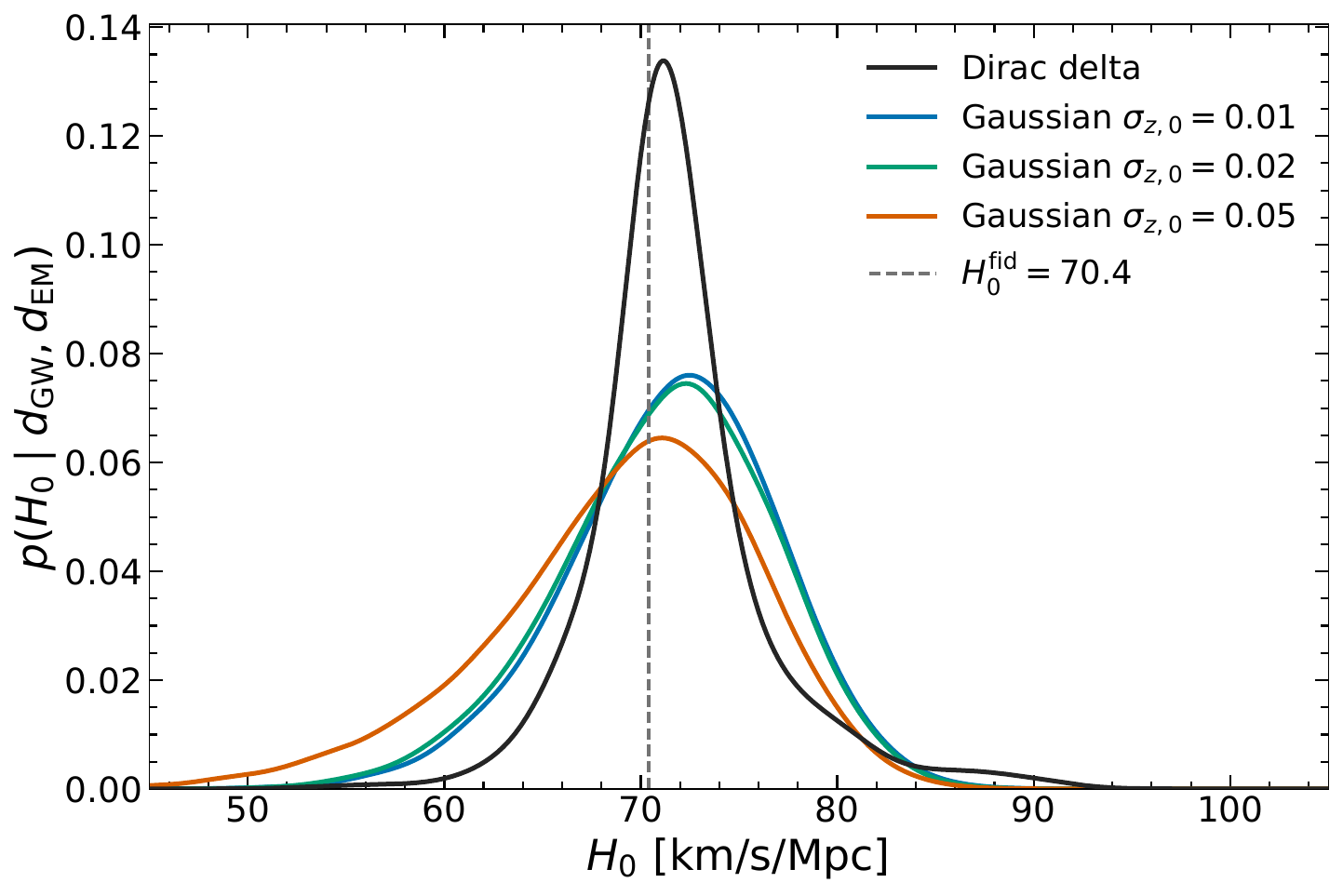}
        \label{fig:H0_posterior_photoz_equal}
    }
    \subfloat[Stellar mass weighting.]{
        \includegraphics[width=0.49\textwidth]{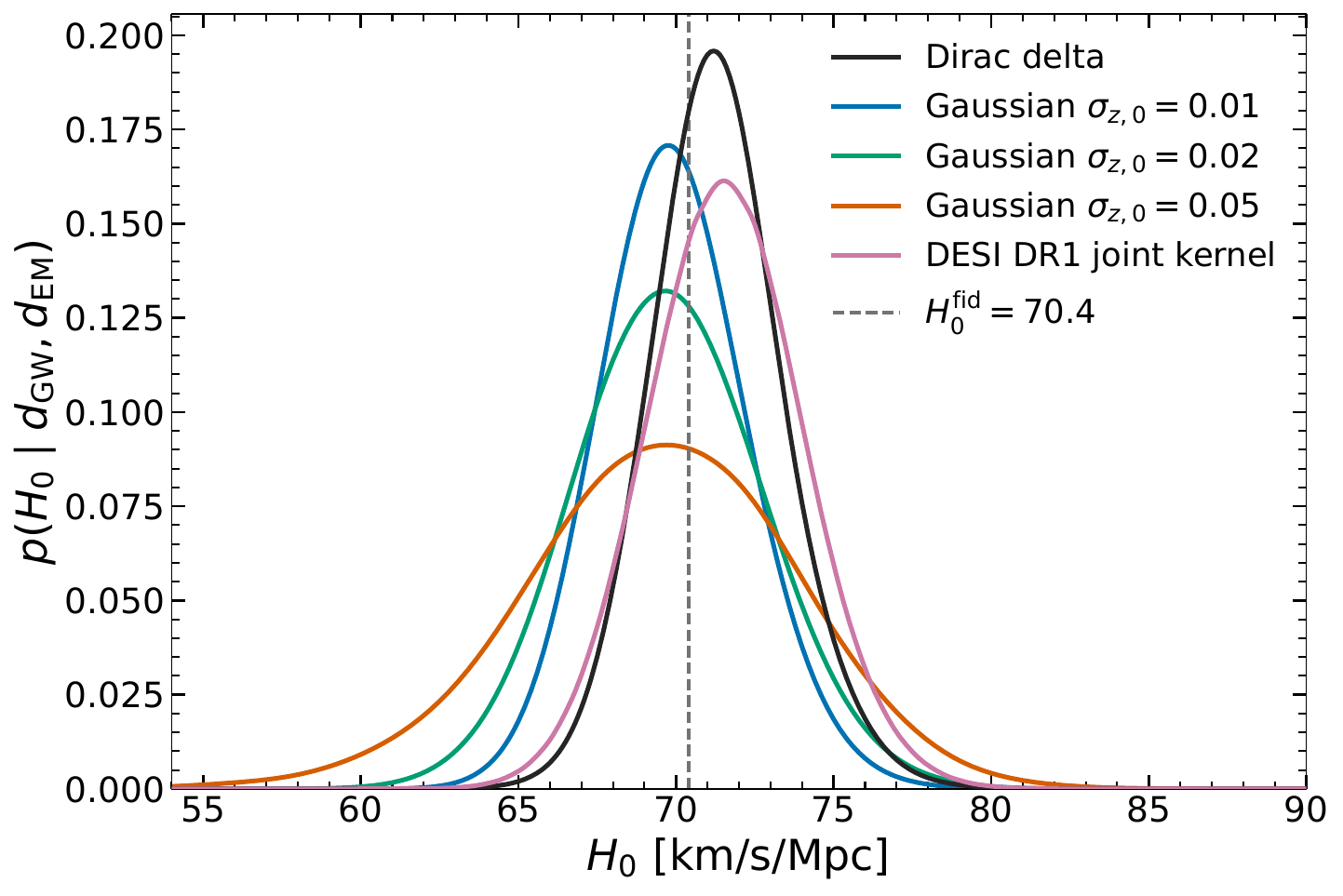}
        \label{fig:H0_posterior_photoz_sm}
    }
    \caption{Influence of photo-$z$ uncertainty models on the combined $H_0$ posterior for a simulated sample of 100 dark siren events, adopting equal (left panel) and SM (right panel) host galaxy weighting. We compare perfectly measured redshifts (Dirac delta limit) with Gaussian photo-$z$ uncertainties of $\sigma_{z,0}=0.01$, $0.02$, and $0.05$. The right panel also includes the empirical DESI DR1-calibrated joint photo-$z$-SM error model. The vertical dashed line indicates the fiducial value $H_0^{\rm fid}=70.4$ km/s/Mpc.}
    \label{fig:H0_posterior_photoz}
\end{figure*}

Table~\ref{tab:photzeffect} and Fig.~\ref{fig:H0_posterior_precision_table} present the $H_0$ constraints obtained under different assumptions for photo-$z$ uncertainties, considering both equal and SM host galaxy weighting. We investigate three Gaussian photo-$z$ error models, with $\sigma_{z,0}=\{0.01,0.02,0.05\}$, and the limiting case of perfectly measured redshifts. In these scenarios, SM measurement uncertainties are neglected. For comparison, we also consider the empirically calibrated joint photo-$z$-SM likelihood described in Sec.~\ref{sec:mljoinedpdf}, which accounts for correlated, non-Gaussian measurement errors. The resulting combined $H_0$ posteriors for a representative realization of 100 simulated dark sirens are shown in Fig.~\ref{fig:H0_posterior_photoz}, with equal and SM weighting in the left and right panels, respectively.

\begin{table*}
\caption{Impact of photo-$z$ uncertainties on the dark siren measurement of $H_0$ for equal and SM host galaxy weighting. Results are averaged over the 20 realizations, each containing 100 GW events with $\hat d_L<1600\,{\rm Mpc}$ and $A_{90\%}<10\,{\rm deg}^2$. We report the mean posterior peak and $68.3\%$ CI. The bias $\Delta H_0$ is defined in Eq.~\eqref{biaseq}. Quantities involving $H_0$ are given in km/s/Mpc.}
\begin{ruledtabular}
\begin{tabular}{cccccc}
 & $H_0$ & $\sigma_{H_{0}}$ & \large{$\frac{\sigma_{H_{0}}}{H_{0}}$} & $\Delta H_0$ & $\left|\frac{\Delta H_0}{\sigma_{H_{0}}}\right|$\\
 \hline\hline
\textbf{Equal host galaxy weighting}\\
\hline 
Perfectly measured redshifts (Dirac delta limit) &  $71.19_{-2.74}^{+4.06}$ & 3.40 & 0.05 & 0.79$\pm0.70$ & 0.23$\pm0.22$ \\
Gaussian photo-$z$ errors ($\sigma_{z,0} = 0.01$) &  $72.48_{-6.15}^{+4.38}$ & 5.26 & 0.07 & 2.08$\pm1.97$ & 0.40$\pm0.40$ \\
Gaussian photo-$z$ errors ($\sigma_{z,0} = 0.02$) &  $72.32_{-6.51}^{+4.37}$ & 5.44 & 0.08 & 1.92$\pm2.20$ & 0.35$\pm0.42$ \\
Gaussian photo-$z$ errors ($\sigma_{z,0} = 0.05$) &  $71.03_{-8.43}^{+4.57}$ & 6.50 & 0.09 & 0.63$\pm0.71$ & 0.10$\pm0.37$ \\
\hline
\textbf{SM host galaxy weighting}\\
\hline 
Perfectly measured redshifts (Dirac delta limit)
& $71.11_{-1.74}^{+2.09}$ & 1.92 & 0.03 & 0.71$\pm1.67$ & 0.37$\pm0.84$ \\
Gaussian photo-$z$ errors ($\sigma_{z,0} = 0.01$) & $69.90_{-2.21}^{+2.29}$ & 2.25 & 0.03 & -0.50$\pm1.62$ & 0.22$\pm0.71$ \\
Gaussian photo-$z$ errors ($\sigma_{z,0} = 0.02$) & $69.49_{-2.65}^{+3.23}$ & 2.94 & 0.04 & -0.91$\pm1.21$ & 0.31$\pm0.39$ \\
Gaussian photo-$z$ errors ($\sigma_{z,0} = 0.05$) & $69.90_{-4.61}^{+3.87}$ & 4.24 & 0.06 & -0.50$\pm0.81$ & 0.12$\pm0.20$ \\
DESI DR1-calibrated joint photo$z$-SM kernel  &  $71.52_{-2.16}^{+2.19}$ & 2.18 & 0.03 & $1.12\pm1.21$ & $0.51\pm0.50$ \\
\end{tabular}
\end{ruledtabular}
\label{tab:photzeffect}
\end{table*}

In the idealized case of perfectly measured redshifts, we obtain uncertainties of $\sigma_{H_0}=3.40$ and $1.92$ km/s/Mpc for equal and SM weighting, respectively. Introducing Gaussian photo-$z$ errors progressively reduces the precision of the $H_0$ constraints. For equal weighting, $\sigma_{H_0}$ increases to $5.26$, $5.44$, and $6.50$ km/s/Mpc for $\sigma_{z,0}=0.01$, $0.02$, and $0.05$, respectively, while the corresponding uncertainties for SM weighting are $2.25$, $2.94$, and $4.24$ km/s/Mpc. The Gaussian photo-$z$ scenarios show no significant systematic bias relative to the injected $H_0$ value. For the empirical joint photo-$z$-SM likelihood, we obtain $H_0=71.52_{-2.16}^{+2.19}$ km/s/Mpc, with a mean bias of $\Delta H_0=1.12\pm1.21$ km/s/Mpc. This corresponds to $|\Delta H_0|/\sigma_{H_0}=0.51\pm0.50$, indicating no statistically significant systematic bias. Furthermore, the improvement in precision from SM weighting becomes less pronounced as the Gaussian photo-$z$ uncertainties increase. Compared to equal weighting, the uncertainty in $H_0$ is reduced by approximately $57\%$ for $\sigma_{z,0}=0.01$, but only $35\%$ for $\sigma_{z,0}=0.05$. This indicates that photo-$z$ uncertainties can substantially limit the precision gains obtained from host galaxy weighting in dark siren analyses (as can be seen from the comparison between the left and middle panels of Fig.~\ref{fig:photoz_pcbc_pH0}).

Although the Gaussian photo-$z$ models show no statistically significant bias relative to the injected value, the equal-weighted mean posterior peak decreases from $72.48$ to $71.03$ km/s/Mpc as $\sigma_{z,0}$ increases from $0.01$ to $0.05$ (Table~\ref{tab:photzeffect} and Fig.~\ref{fig:H0_posterior_precision_table}). This trend is also visible in the representative $H_0$ posteriors shown in Fig.~\ref{fig:H0_posterior_photoz_equal} and is consistent with the smoothing of the galaxy redshift distribution along the line of sight. Broader photo-$z$ PDFs can redistribute probability toward lower redshifts, which, for a fixed GW luminosity distance, favor lower values of $H_0$. The left panel of Fig.~\ref{fig:photoz_pcbc_pH0} illustrates this redistribution for an individual event. A similar behavior was discussed by \citet{Turski2023}. In contrast, the SM weighted results do not exhibit a comparable monotonic trend as $\sigma_{z,0}$ increases. As illustrated by the comparison between the left and middle panels of Fig.~\ref{fig:photoz_pcbc_pH0}, SM weighting modifies the relative contributions of galaxies at different redshifts and retains more pronounced structures in $p_{\rm CBC}(z)$, whereas the equally weighted distribution exhibits a smoother profile that broadly increases with redshift. This difference may affect how photo-$z$ broadening propagates into the inferred $H_0$ posterior.

The impact of photo-$z$ uncertainties on dark siren measurements of $H_0$ has been investigated in several studies. Analyses of GW events detected by the LVK have incorporated full photo-$z$ PDFs from galaxy surveys \citep{Palmese2023,alfradique2024,bom2024,Alfradique2026}, including comparisons with Gaussian approximations. Using GWTC-3 events, \cite{Turski2023} found that neglecting photo-$z$ uncertainties can introduce systematic shifts in $H_0$, while different PDF models produce relatively small differences compared to statistical uncertainties. In simulated O4 and O5 scenarios, \cite{Borghi2024} found that photo-$z$ uncertainty degrades $H_0$ precision by factors of approximately 3 and 9, respectively, relative to spectroscopic redshifts. In contrast, \cite{Cross2025} reported a smaller degradation factor of approximately 1.2 for well-localized events, increasing to 2.1 for larger photo-$z$ uncertainties, while finding no significant bias from realistic photo-$z$ outliers. In our O4-like simulations, Gaussian photo-$z$ uncertainties with $\sigma_{z,0}$=0.01-0.05 degrade $H_0$ precision by factors of 1.55-1.91 for equal weighting and 1.17-2.21 for SM weighting, relative to perfectly measured redshifts. Although direct quantitative comparisons are limited by differences in methodology and event selection, these results are consistent with the expected loss of precision.

In addition to the empirical joint likelihood calibrated using DESI DR1 data, we consider a bivariate Gaussian model, allowing us to examine the effects of measurement uncertainties and their correlations separately. We first fix the correlation coefficient to $\rho=0.6$ and vary the SM uncertainty over $\sigma_{\mu_*}=\{0.10,0.20,0.25\}$, considering two photo-$z$ uncertainty levels, $\sigma_{z,0}=0.01$ and $0.05$. The final $H_0$ constraints are summarized in Panel A of Table~\ref{tab:bigaussian_effect}. We find that SM measurement uncertainties have a relatively small impact on the precision of $H_0$ compared to photo-$z$ uncertainties. For $\sigma_{z,0}=0.01$, including correlated SM errors increases $\sigma_{H_0}$ from $2.25$ to at most $2.35$ km/s/Mpc, corresponding to an additional uncertainty of only $0.10$ km/s/Mpc. This represents approximately $30\%$ of the increase caused by introducing Gaussian photo-$z$ errors relative to the perfectly measured case ($\sigma_{H_0}=1.92$ km/s/Mpc). For $\sigma_{z,0}=0.05$, the photo-$z$-only model yields $\sigma_{H_0}=4.24$ km/s/Mpc, while including correlated SM uncertainties gives values between $4.14$ and $4.27$ km/s/Mpc. This corresponds to a variation of only $-0.10$ to $+0.03$ km/s/Mpc, indicating a negligible additional impact on the $H_0$ precision compared to photo-$z$ uncertainties alone.

The results presented in Panel B of Table~\ref{tab:bigaussian_effect} show the effect of the correlation coefficient $\rho$ on the inferred $H_0$ constraints, keeping the measurement uncertainties fixed at $(\sigma_{z,0},\sigma_{\mu_*})=(0.05,0.25)$. As $\rho$ increases from $0$ to $0.9$, the uncertainty $\sigma_{H_0}$ decreases from $4.95$ to $3.87$ km/s/Mpc, corresponding to a reduction of approximately $22\%$. This improvement can be attributed to the stronger correlation between photo-$z$ and SM errors, which restricts the combinations of measurement errors allowed by the joint likelihood, providing more informative constraints on $H_0$. The tendency towards higher $H_0$ values with increasing photo-$z$ uncertainties (Panel A) and correlation strength (Panel B) is also qualitatively consistent with the analytical approximation presented in Sec.~\ref{sec:analy_gaussian}. Under SM weighting, positive correlations shift the effective host-redshift distribution towards higher redshifts, which can favour larger inferred $H_0$ values at fixed luminosity distance. In all cases, the inferred $H_0$ constraints remain consistent with the injected value within their statistical uncertainties.

\begin{table*}
\centering
\caption{$H_0$ constraints obtained using the bivariate Gaussian EM measurement model. Panel A isolates the relative impact of the photo-$z$ and SM uncertainties at fixed correlation coefficient $\rho=0.6$. Panel B shows the dependence on $\rho$ for the conservative uncertainty model $(\sigma_{z,0},\sigma_{\mu_*})=(0.05,0.25)$. The reported constraints correspond to the mean over the independent realizations.}
\label{tab:bigaussian_effect}
\begin{ruledtabular}
\begin{tabular}{cccccccc}
& $\sigma_{\mu_*}$ & $\rho$ & $H_0$ & $\sigma_{H_0}$
& \large{$\frac{\sigma_{H_0}}{H_0}$}
& $\Delta H_0$
& $\left|\frac{\Delta H_0}{\sigma_{H_0}}\right|$ \\
\hline
\multicolumn{8}{c}{
\textbf{A. Relative impact of photo-$z$ and SM uncertainties}
\quad (with fixed $\rho=0.6$)}
\\
\hline
\multirow{3}{*}{Bivariate Gaussian model ($\sigma_{z,0}=0.01$)}
& 0.10 & 0.6 & $71.72_{-2.22}^{+2.33}$ & 2.28 & 0.03 & 1.32$\pm$1.25 & 0.58$\pm$0.55 \\
& 0.20 & 0.6 & $71.72_{-2.05}^{+2.56}$ & 2.31 & 0.03 & 1.32$\pm$1.25 & 0.57$\pm$0.54 \\
& 0.25 & 0.6 & $71.72_{-2.06}^{+2.64}$ & 2.35 & 0.03 & 1.32$\pm$1.25 & 0.56$\pm$0.53 \\

\multirow{3}{*}{Bivariate Gaussian model ($\sigma_{z,0}=0.05$)}
& 0.10 & 0.6 & $72.73_{-4.60}^{+3.67}$ & 4.14 & 0.06 & 2.33$\pm$1.70 & 0.56$\pm$0.53 \\
& 0.20 & 0.6 & $73.74_{-5.12}^{+3.26}$ & 4.19 & 0.06 & 3.34$\pm$1.56 & 0.80$\pm$0.35 \\
& 0.25 & 0.6 & $74.14_{-5.51}^{+3.03}$ & 4.27 & 0.06 & 3.74$\pm$1.79 & 0.88$\pm$0.40 \\
\hline
\multicolumn{8}{c}{
\textbf{B. Impact of correlated photo-$z$ and SM uncertainties}
\quad (with fixed $\sigma_{z,0}=0.05$, $\sigma_{\mu_*}=0.25$)}
\\
\hline
\multirow{4}{*}{Bivariate Gaussian model ($\sigma_{z,0}=0.05$)}
& 0.25 & 0.0 & $72.12_{-5.74}^{+4.17}$ & 4.95 & 0.07
& $1.72\pm2.10$ & $0.35\pm0.43$ \\
& 0.25 & 0.3 & $73.54_{-5.87}^{+3.26}$ & 4.57 & 0.06
& $3.14\pm1.94$ & $0.69\pm0.40$ \\
& 0.25 & 0.6 & $74.14_{-5.51}^{+3.03}$ & 4.27 & 0.06
& $3.74\pm1.79$ & $0.88\pm0.40$ \\
& 0.25 & 0.9 & $73.74_{-4.35}^{+3.40}$ & 3.87 & 0.05
& $3.34\pm1.53$ & $0.86\pm0.39$ \\
\end{tabular}
\end{ruledtabular}
\end{table*}

\subsubsection{Robustness to EM likelihood approximations}
\label{sec:photoz_mismodeling}
Beyond the effects of EM measurement uncertainties discussed above, mismodeling the joint EM likelihood may introduce systematic errors in the inferred $H_0$, particularly when correlations and non-Gaussian features of photo-$z$ and SM measurement errors are neglected. To assess these effects, we generate mock galaxy measurements using a prescribed joint error model and analyze the same catalog under different approximations to the EM likelihood.

First, to investigate the impact of neglecting correlations between photo-$z$ and SM measurement errors, we adopt a correlated bivariate Gaussian as the joint error model. Its parameters are estimated from the distribution of measurement errors obtained by applying the DESI DR1-calibrated kernel $K_{\rm Mag}$ to the \texttt{\small Magneticum} galaxy population, yielding an effective correlation $\rho_{\rm eff}=0.539$ and uncertainties $\sigma_z=0.01765(1+z)$ and $\sigma_{\mu_*}=0.0884$. Using the SM host galaxy weighted samples, the correctly specified joint EM likelihood yields $H_0=69.49_{-2.59}^{+2.96}$ km/s/Mpc, compared to $H_0=70.30_{-2.86}^{+2.78}$ km/s/Mpc when the correlation is ignored. Both estimates are consistent with the fiducial value at the $1\sigma$ level. Neglecting the correlation shifts the inferred $H_0$ by $0.81$ km/s/Mpc, corresponding to approximately $0.3$ times the posterior uncertainty, while its width changes by less than 2\%. These results show that, under the assumed bivariate Gaussian error model, an unbiased estimate of $H_0$ is obtained even when the correlation is ignored in the analysis.

Additionally, we consider a more realistic scenario to assess the potential systematic effects of approximating the joint EM likelihood with a bivariate Gaussian. In this case, the mock galaxy measurements are generated using the empirical DESI DR1-calibrated kernel $K_{\rm Mag}$ and subsequently analyzed using Gaussian approximations centered on the peaks of the empirical PDFs, preserving the individual photo-$z$ and SM uncertainties, but assuming two cases: (1) preserving the correlation between SM and the photo-$z$ of each galaxy, and (2) assuming independent measurement errors. 

Assuming the correct joint EM likelihood, we obtain $H_0=71.52_{-2.16}^{+2.19}$ km/s/Mpc, whereas the correlated and uncorrelated Gaussian approximations yield $H_0=69.70_{-2.20}^{+3.00}$ and $69.70_{-2.23}^{+2.98}$ km/s/Mpc, respectively. All three estimates are consistent with the fiducial value, indicating no significant bias from the Gaussian approximations. Nevertheless, both approximations increase the posterior uncertainty by approximately 20\%, indicating that neglecting the non-Gaussian features of the joint photo-$z$-SM error distributions can degrade the precision of $H_0$. 

\subsection{Effects of selection function mismodeling}

We investigate how incorrect population assumptions entering the selection function $\beta(H_0)$ affect $H_0$ measurements by considering two sources of mismodeling. First, we recompute the GW detection probability $P_{\rm det}^{\rm GW}(z,H_0)$ following the Monte Carlo procedure described in Sec.~\ref{sec:selectionFunction}, but assuming BBH mass distributions different from the fiducial \textsc{Power Law+Peak} model used to generate the simulated dark sirens. Second, we retain the fiducial detection probability but introduce an incorrect redshift dependence through $p_{\rm rate}$, analysing events generated without additional delay-time evolution using the $p_{\rm rate}^{\rm equal+\tau}$ and $p_{\rm rate}^{\rm SM+\tau}$ prescriptions of Eq.~\eqref{four_rate_models}. In both tests, photo-$z$ and SM are assumed to be perfectly measured, as in scenario 1 of Sec.~\ref{sec:EM_models}. Unless otherwise stated, we consider realizations of 100 well-localized dark sirens with $A_{90\%}<10\,{\rm deg}^2$.

\subsubsection{BBH mass population model}

\begin{figure}
    \centering
    \includegraphics[width=\linewidth]{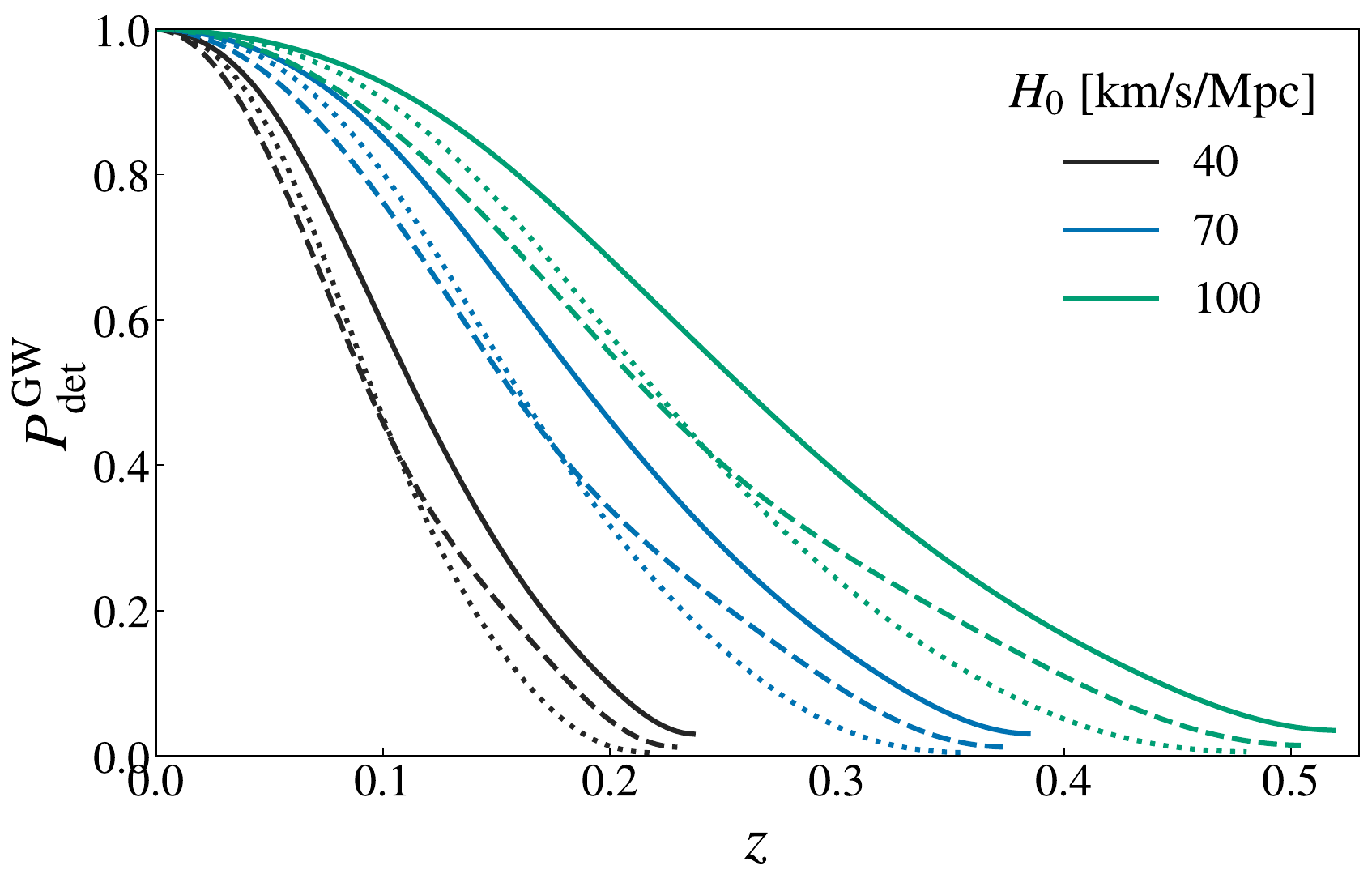}
    \caption{GW detection probability $P^{\rm GW}_{\rm det}(z,H_0)$, defined in Eq.~\eqref{pGWDet}, as a function of redshift for the \textsc{Power Law+Peak} (solid), \textsc{Power Law+Spline} (dashed) and \textsc{Power Law+Dip+Break} (dotted) mass models, for different values of $H_0$.}
    \label{fig:pDet}
\end{figure}

Figure \ref{fig:pDet} compares $P^\mathrm{GW}_\mathrm{det}$ for the three models at three values of $H_0$. At fixed $H_0$, the fiducial \textsc{Power Law+Peak} model consistently yields the highest detection probability, reaching approximately 0.44 at $z=0.2$ and $H_0 = 70$ km/s/Mpc, compared to $0.33$ and $0.30$ for the \textsc{Power Law+Spline} and \textsc{Power Law + Dip + Break} models, respectively. To understand how the different features of the BBH mass distributions affect GW detectability, we compared injected binaries with those passing the GW detection cuts assumed. The higher detection probability of the fiducial \textsc{Power Law+Peak} model is consistent with its larger contribution of high chirp mass, nearly equal-mass binaries to the detected population. These systems are generally more detectable, contributing to the differences in $P_{\rm det}^{\rm GW}$ among the mass models.

Panel A of Table~\ref{tab:selection_mismodeling} presents the $H_0$ measurements obtained using the three BBH mass models to compute $P^\mathrm{GW}_\mathrm{det}$. The fiducial \textsc{Power Law+Peak} model yields $H_0=71.11^{+2.09}_{-1.74}$ km/s/Mpc, with $\sigma_{H_0}=1.92$ km/s/Mpc. All three mass models recover $H_0$ measurements consistent with the injected value within their 68\% CI, with mean biases smaller than the dispersion across realizations, corresponding to $|\Delta H_0|/\sigma_{H_0}=0.37$, $0.47$, and $0.86$ for the \textsc{Power Law+Peak}, \textsc{Power Law+Spline}, and \textsc{Power Law+Dip+Break} models, respectively. Relative to the fiducial model, \textsc{Power Law+Spline} produces only a $\sim1\%$ increase in $\sigma_{H_0}$, whereas \textsc{Power Law+Dip+Break} reduces it by approximately 9\% and shifts the inferred $H_0$ by -2.22 km/s/Mpc, while remaining consistent with the injected value. Overall, we found that BBH mass-distribution mismodeling produces relatively small changes in the dispersion of $H_0$ measurements, at most $\sim9\%$, compared to the $17\%$ increase associated with photo-$z$ uncertainties even in the optimistic scenario of $\sigma_{z,0}=0.01$ (Sec.~\ref{sec:photoz_uncertainties}) and the approximately $20\%$ increase in posterior uncertainty from approximating the joint EM likelihood with a bivariate Gaussian (Sec.~\ref{sec:photoz_mismodeling}). These changes are comparable to or larger than the additional $\sim4\%$ effect of SM measurement uncertainties (Sec.~\ref{sec:photoz_uncertainties}), depending on the assumed BBH mass model.

\begin{table*}
\caption{Impact of population mismodeling on $H_0$ measurements. (A) Different BBH mass distributions assumed in the calculation of $P_{\rm det}^{\rm GW}$, using SM host galaxy weighting. (B) Different merger rate evolution prescriptions, adopting the
fiducial \textsc{Power Law+Peak} mass model. Results are obtained from 20 realizations of 100 dark sirens. We report the mean posterior peak, the corresponding uncertainties, $\sigma_{H_0}$, and the bias $\Delta H_0$ defined in Eq.~\eqref{biaseq}. All values of $H_0$, its uncertainties, $\sigma_{H_0}$, and $\Delta H_0$ are given in units of km/s/Mpc.}
\begin{ruledtabular}
\begin{tabular}{lccccc}
 & $H_0$ & $\sigma_{H_0}$ & $\displaystyle\frac{\sigma_{H_0}}{H_0}$ & $\Delta H_0$ & $\displaystyle\left|\frac{\Delta H_0}{\sigma_{H_0}}\right|$ \\
\hline\hline
\multicolumn{6}{c}{\textbf{A. BBH mass distribution mismodeling}} \\
\hline
Fiducial \textsc{Power Law+Peak} & $71.11_{-1.74}^{+2.09}$ & 1.92 & 0.03 & 0.71$\pm1.67$ & $0.37\pm0.87$ \\
\textsc{Power Law+Spline} & $71.31_{-1.77}^{+2.11}$ & 1.94 & 0.03 & $0.91\pm1.69$ & $0.47\pm0.87$ \\
\textsc{Power Law+Dip+Break} & $68.89_{-1.19}^{+2.30}$ & 1.75 & 0.03 & $-1.51\pm1.01$ & $0.86\pm0.58$ \\
\hline\hline
\multicolumn{6}{c}{\textbf{B. Merger rate evolution mismodeling}} \\
\hline
\multicolumn{6}{l}{\textit{SM weighting, $A_{90\%}<10\,{\rm deg}^2$}} \\
\hline
No time delay & $71.11_{-1.74}^{+2.09}$ & 1.92 & 0.03 & $0.71\pm1.67$ & $0.37\pm0.87$ \\
$\tau=1$ Gyr & $71.52_{-1.93}^{+2.00}$ & 1.97 & 0.03 & $1.12\pm1.84$ & $0.57\pm0.93$ \\
$\tau=5$ Gyr & $71.31_{-1.91}^{+1.94}$ & 1.92 & 0.03 & $0.91\pm1.69$ & $0.47\pm0.88$ \\
\hline
\multicolumn{6}{l}{\textit{Equal weighting, $A_{90\%}<10\,{\rm deg}^2$}} \\
\hline
No time delay & $71.19_{-2.74}^{+4.06}$ & 3.40 & 0.05 & 0.79$\pm0.70$ & $0.23\pm0.22$ \\
$\tau=1$ Gyr & $71.16_{-2.26}^{+7.77}$ & 5.02 & 0.07 & $0.76\pm0.36$ & $0.15\pm0.07$ \\
$\tau=5$ Gyr & $71.62_{-2.45}^{+7.36}$ & 4.91 & 0.07 & $1.22\pm0.62$ & $0.25\pm0.13$ \\
\hline
\multicolumn{6}{l}{\textit{Equal weighting, $A_{90\%}<100\,{\rm deg}^2$}} \\
\hline
No time delay & $70.00_{-4.60}^{+11.81}$ & 8.20 & 0.12 & $-0.40\pm0.67$ & $0.05\pm0.08$ \\
$\tau=1$ Gyr  & $71.50_{-5.63}^{+10.92}$ & 8.28 & 0.12 & $1.10\pm1.20$ & $0.13\pm0.15$ \\
$\tau=5$ Gyr & $71.50_{-5.46}^{+10.55}$ & 8.00 & 0.11 & $1.10\pm1.10$ & $0.14\pm0.14$ \\ 
\end{tabular}
\end{ruledtabular}
\label{tab:selection_mismodeling}
\end{table*}

\subsubsection{Time delay in compact binary formation and merger}

\begin{figure*}
    \centering
    \includegraphics[width=\linewidth]{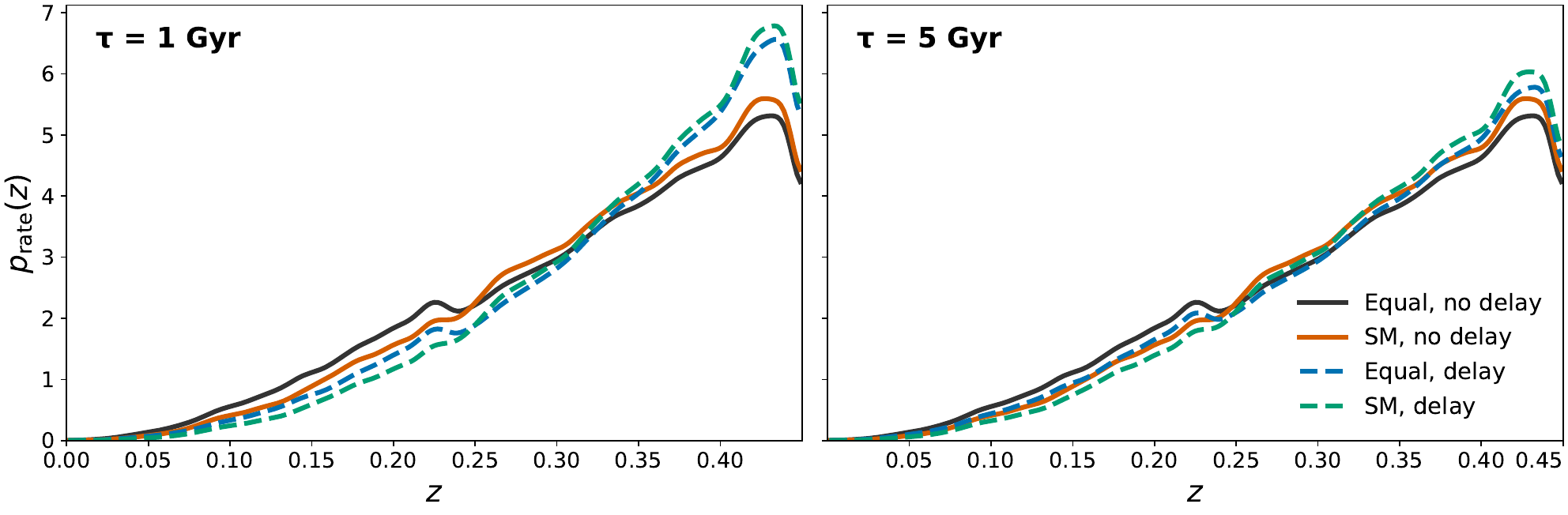}
    \caption{Host galaxy probability as a function of redshift for the four $p_{\rm rate}$ models defined in Eq.~\eqref{four_rate_models}, considering equal and SM weighting with and without additional merger rate evolution. The left and right panels correspond to $\tau=1$ and $5\,\mathrm{Gyr}$, respectively. Solid curves include only cosmological time dilation, while dashed curves additionally account for the delayed merger rate evolution $\mathcal R^\tau(z)$.}
    \label{fig:prate}
\end{figure*}

Here, we test whether mismodeling the redshift evolution of the merger rate affects the $H_0$ measurement. Population-synthesis simulations predict a broad range of BBH merger delay times across different formation channels \cite{bpop,Neijssel2019}, with a mean of approximately $2.5\,\mathrm{Gyr}$ for a representative combined population. Motivated by these results, we adopt $\tau=1$ and $5\,\mathrm{Gyr}$ as illustrative short- and long-delay scenarios, with the latter providing a conservative test of the impact of merger rate mismodeling on $H_0$ measurements. Figure~\ref{fig:prate} shows the host galaxy probability as a function of redshift for the four $p_{\rm rate}$ prescriptions adopted in this work (Eq.~\ref{four_rate_models}). We quantify the difference between any two curves, $p_a(z)$ and $p_b(z)$, using their total-variation distance,
\begin{equation}
D_{\rm TV}(p_a,p_b) = \frac{1}{2}\int_0^{z_{\rm max}}\left|p_a(z)-p_b(z)\right|\,dz,
\end{equation}
where $z_{\rm max}=0.45$ corresponds to the maximum redshift of the \texttt{Magneticum} galaxy catalog. In the absence of additional merger rate evolution, equal weighting traces the redshift distribution of galaxies in the \texttt{Magneticum} catalog, which broadly follows the comoving volume element $dV_c/dz$. SM weighting, however, assigns relatively higher probabilities to galaxies at larger redshifts, yielding a small total-variation distance of $D_{\rm TV}=0.039$ between the two distributions, although such differences were found not to introduce a systematic bias in $H_0$ measurements for well-localized GW events in \citet{Alfradique2025}. The inclusion of delayed merger rate evolution shifts the host galaxy probability towards higher redshifts, with a stronger effect for $\tau=1\,\mathrm{Gyr}$. In this case, the total-variation distance relative to the corresponding no-delay model is $D_{\rm TV}=0.079$ for equal weighting and $0.073$ for SM weighting, approximately twice the difference induced by SM weighting alone ($D_{\rm TV}=0.039$). For $\tau=5\,\mathrm{Gyr}$, these distances decrease to $0.033$ and $0.030$, respectively, becoming slightly smaller than the effect of SM weighting alone. The smaller effect observed for $\tau=5\,\rm{Gyr}$ arises because longer delay times smooth the evolution of the merger rate, making $\mathcal{R}^\tau(z)$ less sensitive to variations in the cosmic star formation history over the redshift range considered. Consequently, shorter delays produce larger deviations from the no-delay prescriptions.

The $H_0$ measurements obtained assuming delayed BBH merger rate evolution with $\tau=1$ and $5\,\rm{Gyr}$ are presented in Panel B of Table~\ref{tab:selection_mismodeling}. For well-localized events ($A_{90\%}<10\,\rm{deg}^2$), the impact of merger rate mismodeling strongly depends on the host galaxy weighting. With SM weighting, $\sigma_{H_0}$ increases by only 3\% for $\tau=1\,\mathrm{Gyr}$ and remains unchanged for $\tau=5\,\rm{Gyr}$. In contrast, equal weighting produces increases of approximately $48\%$ and $44\%$, respectively, accompanied by an increase in the upper CI. The mean biases reach $\Delta H_0=0.76\pm0.36$ and $1.22\pm0.62$ km/s/Mpc, respectively, corresponding to deviations of approximately $2\sigma$, although their magnitudes remain below the dispersion across realizations, with $|\Delta H_0|/\sigma_{H_0}=0.15$ and $0.25$.

Moreover, to investigate the impact of GW sky localization on merger rate mismodeling, we also consider a less restrictive localization cut ($A_{90\%}<100\,\mathrm{deg}^2$). The dispersion changes by less than $3\%$, while the mean bias increases from $\Delta H_0=-0.40\pm0.67$ km/s/Mpc without additional rate evolution to $1.10\pm1.20$ and $1.10\pm1.10$ km/s/Mpc for $\tau=1$ and $5\,\mathrm{Gyr}$, respectively. These offsets correspond to $|\Delta H_0|/\sigma_{H_0}=0.13$ and $0.14$. Overall, we found that merger rate mismodeling primarily affects the dispersion of $H_0$ measurements for equally weighted, well-localized events, with a maximum increase of $48\%$. This is substantially larger than the $\sim9\%$ changes associated with BBH mass distribution mismodeling and approaches the $\sim55\%$ increase caused by optimistic photo-$z$ uncertainties under equal weighting (Sec.~\ref{sec:photoz_uncertainties}). For SM weighting, however, the effect is limited to $\sim3\%$, below the $17\%$ increase from optimistic photo-$z$ uncertainties. 

\section{Conclusions}\label{sec:conclusion}

We have investigated how galaxy measurement uncertainties and incorrect assumptions about the BBH population affect the precision and accuracy of statistical dark siren measurements of $H_0$. The analysis is based on 20 independent realizations of 100 simulated BBH events, assuming sensitivities representative of the LIGO–Virgo O4 observing run, with sky localizations reconstructed using \texttt{BAYESTAR} and potential host galaxies drawn from the \texttt{Magneticum} simulation. Four treatments of the electromagnetic measurement likelihood are considered: perfectly measured redshifts and stellar masses, Gaussian photo-$z$ errors with perfectly measured SM, correlated bivariate Gaussian uncertainties, and an empirical joint photo-$z$–SM error model calibrated using DESI DR1 data. The effects of incorrect BBH mass distributions and merger rate evolution models are also investigated, considering both equal and SM host galaxy weighting.

We find that photo-$z$ uncertainties are the dominant source of degradation in $H_0$ precision among the effects investigated. For Gaussian photo-$z$ errors with $\sigma_{z,0}$ between 0.01 and 0.05, the posterior uncertainty increases by factors of approximately 1.55–1.91 for equal weighting and 1.17–2.21 for SM weighting, relative to perfectly measured redshifts. Furthermore, the improvement in precision obtained with SM weighting decreases from approximately 57\% to 35\% as $\sigma_{z,0}$ increases from 0.01 to 0.05. These uncertainties smooth the LOS redshift prior, reducing the information available to identify potential host galaxies and limiting the precision gains from SM weighting. We then extend the analysis to a bivariate Gaussian model to account for SM measurement uncertainties and possible correlations between photo-$z$ and SM errors. We show that SM measurement uncertainties have a smaller impact on the $H_0$ constraints, while increasing $\rho$ from 0 to 0.9 reduces the posterior uncertainty by approximately 22\%. However, the empirical DESI DR1-calibrated error distribution exhibits non-Gaussian features and correlations that vary with galaxy properties, which cannot be fully described by a single bivariate Gaussian. By approximating this distribution with a bivariate Gaussian, we found that the posterior uncertainty increases by $\approx20\%$, even when correlations are ignored, without introducing a statistically significant bias in the $H_0$ measurement.

Additionally, we explore how incorrect assumptions about the BBH population affect the inferred $H_0$ constraints, depending on the population properties being mismodeled. Adopting different BBH mass distributions in the GW detection probability changes the posterior uncertainty by at most $\sim 9\%$, with \textsc{Power Law+Dip+Break} model leading to a shift in the posterior peak by -2.2 km/s/Mpc relative to the fiducial model but still less than the statistical uncertainty. Similarly, we found that an incorrect redshift evolution of the merger rate does not bias $H_0$, but it can increase the dispersion of the measurement. For well-localized events ($A_{90\%} < 10\,{\rm deg}^2$), the $H_0$ uncertainty increases by a factor of up to 48\% under equal weighting, compared to only 3\% with SM weighting. For events with $A_{90\%}<100\,{\rm deg}^2$, the effect under equal weighting is instead reflected primarily in the mean bias in $H_0$, which reaches 1.1 km/s/Mpc, while the posterior uncertainty changes by less than 3\%. Although no statistically significant bias is found, the dependence of dark siren measurements on the assumed BBH mass distribution and merger rate evolution suggests that jointly inferring these properties with cosmological parameters could help mitigate systematic errors arising from population mismodeling \cite{Mastrogiovanni2021, Gray2023, Borghi2024, Li_2026}.

Our analysis focuses on samples of 100 well-localised BBH events, whose accumulation is estimated to require approximately 8 years of observations at O4 sensitivity or at least 3 years at O5 sensitivity. Extending the investigation to samples spanning a broader range of GW localization areas will therefore be important for assessing the impact of these systematics under more representative observational conditions. In addition, we assume a complete galaxy catalogue, although catalogue incompleteness may introduce systematic effects comparable to those investigated here. This completeness, however, holds only within the simulation volume: owing to the finite redshift extent of the \texttt{\small Magneticum} lightcone and the event-specific restrictions imposed on the candidate host galaxy population, the catalogue does not necessarily cover the full physically accessible source population over the entire $H_0$ prior range. Our numerical results should therefore be interpreted within the catalogue volume and localization restrictions considered in this work. Assessing the combined impact of catalogue incompleteness, galaxy measurement uncertainties, and population mismodeling is therefore an important direction for future work. Furthermore, we restrict the cosmological information extracted from GW observations to luminosity distance and sky localization ($d_{\rm GW} = \{\hat{d}_{L}^{\rm GW}, \hat{\Omega}^{\rm GW}\}$), without exploiting the additional information encoded in the intrinsic BBH mass distribution (spectral sirens; \citealt{Ezquiaga2021,Ezquiaga2022,Borghi2024}) and mass-spin correlations (spinning spectral sirens; \citealt{Tong2025}). Although the BBH mass distribution is accounted for in the GW selection function, these population properties are not explicitly taken into account in the GW likelihood or the LOS redshift prior. Similarly, the merger rate evolution is described by fixed prescriptions rather than inferred jointly with $H_0$. A natural extension of this framework is therefore to combine galaxy host information with mass and spin population information, in order to jointly infer the cosmological and BBH population parameters, which will be an important step toward assessing the robustness and potential of dark siren measurements with current and future GW catalogues.

\section*{Acknowledgements}
We acknowledge Alex Saro and Klaus Dolag for the \texttt{\small Magneticum} \citep{Hirschmann2014}. The authors made use of Sci-Mind servers machines developed by the CBPF AI LAB team and would like to thank Paulo Russano and Marcelo Portes de Albuquerque for all the support in infrastructure matters. C.R.B. acknowledges the financial support from CNPq (316072/2021-4) and from FAPERJ (grants 201.456/2022 and 210.330/2022) and the FINEP contract 01.22.0505.00 (ref. 1891/22). N.T. acknowledges the financial support from Coordenação de Aperfeiçoamento de Pessoal de Nível Superior (CAPES, grant no. 88887.991894/2024-00).

\nocite{*}

\bibliography{apssamp}

@PREAMBLE{
 "\providecommand{\noopsort}[1]{}" 
 # "\providecommand{\singleletter}[1]{#1}%" 
}

@article{Mastrogiovanni2021,
    author = "Mastrogiovanni, S. and Leyde, K. and Karathanasis, C. and Chassande-Mottin, E. and Steer, D. A. and Gair, J. and Ghosh, A. and Gray, R. and Mukherjee, S. and Rinaldi, S.",
    title = "{On the importance of source population models for gravitational-wave cosmology}",
    eprint = "2103.14663", archivePrefix = "arXiv", primaryClass = "gr-qc",
    doi = "10.1103/PhysRevD.104.062009",
    journal = "Phys. Rev. D", volume = "104", number = "6", pages = "062009", year = "2021"
}

@article{Paulino2022,
	author = {Paulino-Afonso, A. and González-Gaitán, S. and Galbany, L. and others},
	title = {Systematic errors on optical-SED stellar-mass estimates for galaxies across cosmic time and their impact on cosmology},
	DOI= "10.1051/0004-6361/202142577",
	url= "https://doi.org/10.1051/0004-6361/202142577",
	journal = {A\&A},
	year = 2022,
	volume = 662,
	pages = "A86",
}

@article{Roediger2015,
    author = {Roediger, Joel C. and Courteau, Stéphane},
    title = {On the uncertainties of stellar mass estimates via colour measurements},
    fjournal = {Monthly Notices of the Royal Astronomical Society},
    journal = {MNRAS},
    volume = {452},
    number = {3},
    pages = {3209-3225},
    year = {2015},
    month = {09},
    issn = {0035-8711},
    doi = {10.1093/mnras/stv1499},
    url = {https://doi.org/10.1093/mnras/stv1499}
}

@article{Mucesh2021,
    author = {Mucesh, S and Hartley, W G and Palmese, A and others},
    title = {A machine learning approach to galaxy properties: joint redshift–stellar mass probability distributions with Random Forest},
    fjournal = {Monthly Notices of the Royal Astronomical Society},
    journal = {MNRAS},
    volume = {502},
    number = {2},
    pages = {2770-2786},
    year = {2021},
    month = {04},
    issn = {0035-8711},
    doi = {10.1093/mnras/stab164},
    url = {https://doi.org/10.1093/mnras/stab164}
}

@article{Thorp2024,
doi = {10.3847/1538-4357/ad7736},
url = {https://doi.org/10.3847/1538-4357/ad7736},
year = {2024},
month = {oct},
publisher = {The American Astronomical Society},
volume = {975},
number = {1},
pages = {145},
author = {Thorp, Stephen and Alsing, Justin and Peiris, Hiranya V. and others},
title = {pop-cosmos: Scaleable Inference of Galaxy Properties and Redshifts with a Data-driven Population Model},
fjournal = {The Astrophysical Journal},
journal = {ApJ}
}

@article{Hahn2024,
doi = {10.3847/1538-4357/ad19c8},
url = {https://doi.org/10.3847/1538-4357/ad19c8},
year = {2024},
month = {feb},
publisher = {The American Astronomical Society},
volume = {963},
number = {1},
pages = {56},
author = {Hahn, ChangHoon and Aguilar, Jessica Nicole and Alam, Shadab and others},
title = {PROVABGS: The Probabilistic Stellar Mass Function of the BGS One-percent Survey},
fjournal = {The Astrophysical Journal},
journal = {ApJ}
}

@article{Alsing2024,
doi = {10.3847/1538-4365/ad5c69},
url = {https://doi.org/10.3847/1538-4365/ad5c69},
year = {2024},
month = {sep},
publisher = {The American Astronomical Society},
volume = {274},
number = {1},
pages = {12},
author = {Alsing, Justin and Thorp, Stephen and Deger, Sinan and others},
title = {pop-cosmos: A Comprehensive Picture of the Galaxy Population from COSMOS Data},
journal = {ApJS}
}

@article{Farah_2022,
doi = {10.3847/1538-4357/ac5f03},
url = {https://doi.org/10.3847/1538-4357/ac5f03},
year = {2022},
month = {may},
publisher = {The American Astronomical Society},
volume = {931},
number = {2},
pages = {108},
author = {Farah, Amanda and Fishbach, Maya and Essick, Reed and Holz, Daniel E. and Galaudage, Shanika},
title = {Bridging the Gap: Categorizing Gravitational-wave Events at the Transition between Neutron Stars and Black Holes},
fjournal = {The Astrophysical Journal},
journal = {ApJ}
}

@article{Fishbach_2020,
doi = {10.3847/2041-8213/aba7b6},
url = {https://doi.org/10.3847/2041-8213/aba7b6},
year = {2020},
month = {aug},
publisher = {The American Astronomical Society},
volume = {899},
number = {1},
pages = {L8},
author = {Fishbach, Maya and Essick, Reed and Holz, Daniel E.},
title = {Does Matter Matter? Using the Mass Distribution to Distinguish Neutron Stars and Black Holes},
journal = {ApJL}
}

@article{Fishbach_2018,
doi = {10.3847/2041-8213/aad800},
url = {https://doi.org/10.3847/2041-8213/aad800},
year = {2018},
month = {aug},
publisher = {The American Astronomical Society},
volume = {863},
number = {2},
pages = {L41},
author = {Fishbach, Maya and Holz, Daniel E. and Farr, Will M.},
title = {Does the Black Hole Merger Rate Evolve with Redshift?},
journal = {ApJL}
}

@article{Talbot_2018,
doi = {10.3847/1538-4357/aab34c},
url = {https://doi.org/10.3847/1538-4357/aab34c},
year = {2018},
month = {apr},
publisher = {The American Astronomical Society},
volume = {856},
number = {2},
pages = {173},
author = {Talbot, Colm and Thrane, Eric},
title = {Measuring the Binary Black Hole Mass Spectrum with an Astrophysically Motivated Parameterization},
journal = {ApJ}
}

@article{Li_2026,
doi = {10.3847/1538-4357/ae6100},
url = {https://doi.org/10.3847/1538-4357/ae6100},
year = {2026},
month = {may},
journal = {ApJ},
volume = {1003},
number = {2},
pages = {176},
author = {Li, Zhuotao and Gray, Rachel and Heng, Ik Siong},
title = {Using Gravitational-wave Dark Sirens to Choose between Host Galaxy Weighting Models},
fjournal = {The Astrophysical Journal}
}

@ARTICLE{Artale2019a,
  title = "Host galaxies of merging compact objects: mass, star formation rate, metallicity, and colours",
  author = "Artale, M. C. and Mapelli, M. and Giacobbo, N. and et al.",
  journal = "MNRAS",
  volume = "487",
  pages = "1675–1688",
  year = "2019",
  month = "May",
  fjournal = "Monthly Notices of the Royal Astronomical Society",
  doi = "10.1093/mnras/stz1382",
  url = "https://doi.org/10.1093/mnras/stz1382"
}

@article{Myles2021,
  author  = {Myles, J. and others},
  title   = {Dark Energy Survey Year 3 results: redshift calibration of the weak lensing source galaxies},
  fjournal = {Monthly Notices of the Royal Astronomical Society},
  journal = {MNRAS},
  volume  = {505},
  pages   = {4249--4277},
  year    = {2021},
  doi     = {10.1093/mnras/stab1515}
}

@article{EuclidDesprez2020,
  author  = {{Euclid Collaboration} and Desprez, G. and others},
  title   = {Euclid preparation. X. The Euclid photometric-redshift challenge},
  fjournal = {Astronomy \& Astrophysics},
  journal = {A\&A},
  volume  = {644},
  pages   = {A31},
  year    = {2020},
  doi     = {10.1051/0004-6361/202039403}
}

@article{Schmidt2020,
  title = {Evaluation of probabilistic photometric redshift estimation approaches for The Rubin Observatory Legacy Survey of Space and Time (LSST)},
  author = {Schmidt,  S J and Malz,  A I and Soo,  J Y H and others},
  fjournal = {Monthly Notices of the Royal Astronomical Society},
  journal = {MNRAS},
  volume = {499},
  number = {2},
  pages = {1587-1606}, 
  year = {2020},
  month = {12},
  issn = {0035-8711},
  doi = {10.1093/mnras/staa2799},
  url = {https://doi.org/10.1093/mnras/staa2799}
}

@article{Ivezic2019,
  author  = {Ivezi{\'c}, {\v Z}. and others},
  title   = {LSST: From Science Drivers to Reference Design and Anticipated Data Products},
  fjournal = {The Astrophysical Journal},
  journal = {ApJ},
  volume  = {873},
  pages   = {111},
  year    = {2019},
  doi     = {10.3847/1538-4357/ab042c}
}

@article{Zhang2026Rubin,
  author  = {Zhang, T. and others},
  title   = {Photometric redshift estimation for Rubin Observatory Data Preview 1 with Redshift Assessment Infrastructure Layers},
  fjournal = {Monthly Notices of the Royal Astronomical Society},
  journal = {MNRAS},
  volume  = {550},
  number  = {2},
  year    = {2026},
  eid     = {stag1012},
  doi     = {10.1093/mnras/stag1012}
}

@article{Santoliquido2022,
    author = {Santoliquido, Filippo and Mapelli, Michela and Artale, M Celeste and Boco, Lumen},
    title = {Modelling the host galaxies of binary compact object mergers with observational scaling relations},
    fjournal = {Monthly Notices of the Royal Astronomical Society},
    journal = {MNRAS},
    volume = {516},
    number = {3},
    pages = {3297-3317},
    year = {2022},
    month = {11},
    issn = {0035-8711},
    doi = {10.1093/mnras/stac2384},
    url = {https://doi.org/10.1093/mnras/stac2384}
}

@ARTICLE{Artale2019b,
  title = "Mass and star formation rate of the host galaxies of compact binary mergers across cosmic time",
  author = "Artale, M. C. and Mapelli, M. and Bouffanais, Y. and et al.",
  journal = "MNRAS",
  volume = "491",
  pages = "3419–3434",
  year = "2019",
  month = "November",
  fjournal = "Monthly Notices of the Royal Astronomical Society",
  doi = "10.1093/mnras/stz3190",
  url = "https://doi.org/10.1093/mnras/stz3190"
}

@ARTICLE{valenti,
   author = {{Valenti}, S. and {David} and {Sand}, J. and {Yang}, S. and et al.},
    title = "{The Discovery of the Electromagnetic Counterpart of GW170817: Kilonova AT 2017gfo/DLT17ck}",
  journal = {ApJL},
     year = 2017,
    month = oct,
   volume = 848,
      eid = {L24},
    pages = {L24},
      doi = {10.3847/2041-8213/aa8edf},
   adsurl = {http://adsabs.harvard.edu/abs/2017ApJ...848L..24V}
}

@ARTICLE{Gray2023,
  title = "Joint cosmological and gravitational-wave population inference using dark sirens and galaxy catalogues",
  author = "Gray, R. and Beirnaert, F. and Karathanasis, C. and et al.",
  journal = "JCAP",
  volume = "108",
  pages = "042002",
  year = "2023",
  month = "August",
  number = "12",
  fjournal = "Journal of Cosmology and Astroparticle Physics",
  doi = "10.1088/1475-7516/2023/12/023",
  url = "https://doi.org/10.1088/1475-7516/2023/12/023"
}

@ARTICLE{tanvir,
   author = {{Tanvir}, N.~R. and {Levan}, A.~J. and {Gonz{\'a}lez-Fern{\'a}ndez}, C. and et al.},
    title = "{The Emergence of a Lanthanide-rich Kilonova Following the Merger of Two Neutron Stars}",
  journal = {ApJL},
     year = 2017,
    month = oct,
   volume = 848,
      eid = {L27},
    pages = {L27},
      doi = {10.3847/2041-8213/aa90b6},
   adsurl = {http://adsabs.harvard.edu/abs/2017ApJ...848L..27T}
}

@ARTICLE{marcelle17,
       author = {{Soares-Santos}, M. and {Holz}, D.~E. and {Annis}, J. and et al.},
        title = "{The Electromagnetic Counterpart of the Binary Neutron Star Merger LIGO/Virgo GW170817. I. Discovery of the Optical Counterpart Using the Dark Energy Camera}",
      journal = {ApJL},
         year = 2017,
        month = oct,
       volume = {848},
       number = {2},
          eid = {L16},
        pages = {L16},
          doi = {10.3847/2041-8213/aa9059},
       adsurl = {https://ui.adsabs.harvard.edu/abs/2017ApJ...848L..16S}
}

@article {Coulter1556,
	author = {Coulter, D. A. and Foley, R. J. and Kilpatrick, C. D. and et al.},
	title = {Swope Supernova Survey 2017a (SSS17a), the optical counterpart to a gravitational wave source},
	volume = {358},
	number = {6370},
	pages = {1556--1558},
	year = {2017},
	doi = {10.1126/science.aap9811},
	publisher = {American Association for the Advancement of Science},
	issn = {0036-8075},
	URL = {http://science.sciencemag.org/content/358/6370/1556},
	journal = {Science}
}

@ARTICLE{Rauf2023,
  title = "Exploring binary black hole mergers and host galaxies with shark and COMPAS",
  author = "Rauf, L. and Howlett, C. and  Davis, T. M. and et al.",
  journal = "MNRAS",
  volume = "523",
  pages = "5719–5737",
  year = "2024",
  month = "August",
  fjournal = "Monthly Notices of the Royal Astronomical Society",
  doi = "10.1093/mnras/stad1757",
  url = "https://doi.org/10.1093/mnras/stad1757"
}

@article{Neijssel2019,
    author = {Neijssel, Coenraad J and Vigna-Gómez, Alejandro and Stevenson, Simon and others},
    title = {The effect of the metallicity-specific star formation history on double compact object mergers},
    journal = {MNRAS},
    volume = {490},
    number = {3},
    pages = {3740-3759},
    year = {2019},
    month = {12},
    issn = {0035-8711},
    doi = {10.1093/mnras/stz2840},
    url = {https://doi.org/10.1093/mnras/stz2840}
}

@article{Zhou2020,
  title = {The clustering of DESI-like luminous red galaxies using photometric redshifts},
  volume = {501},
  ISSN = {1365-2966},
  url = {http://dx.doi.org/10.1093/mnras/staa3764},
  DOI = {10.1093/mnras/staa3764},
  number = {3},
  fjournal = {Monthly Notices of the Royal Astronomical Society},
  journal = {MNRAS},
  publisher = {Oxford University Press (OUP)},
  author = {Zhou,  Rongpu and Newman,  Jeffrey A and Mao,  Yao-Yuan and others},
  year = {2020},
  month = Dec,
  pages = {3309–3331}
}

@article{Palmese2023,
  title = {A Standard Siren Measurement of the Hubble Constant Using Gravitational-wave Events from the First Three LIGO/Virgo Observing Runs and the DESI Legacy Survey},
  volume = {943},
  ISSN = {1538-4357},
  url = {http://dx.doi.org/10.3847/1538-4357/aca6e3},
  DOI = {10.3847/1538-4357/aca6e3},
  number = {1},
  journal = {ApJ},
  publisher = {American Astronomical Society},
  author = {Palmese,  A. and Bom,  C. R. and Mucesh,  S. and Hartley,  W. G.},
  year = {2023},
  month = Jan,
  pages = {56}
}

@article{Turski2023,
  title = {Impact of modelling galaxy redshift uncertainties on the gravitational-wave dark standard siren measurement of the Hubble constant},
  volume = {526},
  ISSN = {1365-2966},
  url = {http://dx.doi.org/10.1093/mnras/stad3110},
  DOI = {10.1093/mnras/stad3110},
  number = {4},
  fjournal = {Monthly Notices of the Royal Astronomical Society},
  journal = {MNRAS},
  publisher = {Oxford University Press (OUP)},
  author = {Turski,  Cezary and Bilicki,  Maciej and Dálya,  Gergely and Gray,  Rachel and Ghosh,  Archisman},
  year = {2023},
  month = Oct,
  pages = {6224–6233}
}

@article{alfradique2024,

    author = {Alfradique, V and Bom, C R and Palmese, A and others},

    title = "{A dark siren measurement of the Hubble constant using gravitational wave events from the first three LIGO/Virgo observing runs and DELVE}",

    fjournal = {Monthly Notices of the Royal Astronomical Society},

   journal = {MNRAS},

    pages = {3249–3259},

    year = {2024},

    month = {February},

    volume = {528},

    doi = {10.1093/mnras/stae086},

    url = {https://doi.org/10.1093/mnras/stae086}

}

@article{bom2024,
    author = {Bom, C. R. and Alfradique, V. and Palmese, A. and Teixeira, G. and et al.},
    title = "{A dark standard siren measurement of the Hubble constant
    following LIGO/Virgo/KAGRA O4a and previous runs}",
    fjournal = {Monthly Notices of the Royal Astronomical Society},
    journal = {MNRAS},
    pages = {961–975},
    year = {2024},
    month = {October},
    volume = {535},
    doi = {10.1093/mnras/stae2390},
    url = {https://doi.org/10.1093/mnras/stae2390}
}

@article{Alfradique2026,
    author = {Alfradique, V. and Bom, C. and Teixeira, G. and Santos, A.}, 
    title = "{Improved constraint on the Hubble constant from dark sirens with LIGO/Virgo/KAGRA O4a}",
    journal = {JCAP},
    year = {2026},
    volume={2026},
    number={08},
    pages={068},
    doi={10.1088/1475-7516/2026/08/068},
    url = {https://doi.org/10.1088/1475-7516/2026/08/068}
}

@article{bom2024standardAGN,
  title = {Standard siren cosmology with gravitational waves from binary black hole mergers in active galactic nuclei},
  author = {Bom, C. R. and Palmese, A.},
  journal = {Phys. Rev. D},
  volume = {110},
  issue = {8},
  pages = {083005},
  numpages = {14},
  year = {2024},
  month = {Oct},
  publisher = {American Physical Society},
  doi = {10.1103/PhysRevD.110.083005},
  url = {https://link.aps.org/doi/10.1103/PhysRevD.110.083005}
}

@article{Borghi2026,
  title = {Echoes from the dark: Galaxy catalog incompleteness in standard siren cosmology},
  volume = {706},
  ISSN = {1432-0746},
  url = {http://dx.doi.org/10.1051/0004-6361/202557354},
  DOI = {10.1051/0004-6361/202557354},
  journal = {A\&A},
  publisher = {EDP Sciences},
  author = {Borghi,  Nicola and Moresco,  Michele and Tagliazucchi,  Matteo and Cuomo,  Giulia},
  year = {2026},
  month = Feb,
  pages = {A199}
}

@article{Bell2003,
doi = {10.1086/378847},
url = {https://doi.org/10.1086/378847},
year = {2003},
month = {dec},
publisher = {},
volume = {149},
number = {2},
pages = {289},
author = {Bell, Eric F. and McIntosh, Daniel H. and Katz, Neal and Weinberg, Martin D.},
title = {The Optical and Near-Infrared Properties of Galaxies. I.
Luminosity and Stellar Mass Functions},
fjournal = {The Astrophysical Journal Supplement Series},
journal = {ApJS}
}

@article{Naveed2026,
    author = {Naveed, Khuzaifa and Turski, Cezary and Ghosh, Archisman},
    title = {Dark standard siren cosmology with bright galaxy subsets},
    fjournal = {Monthly Notices of the Royal Astronomical Society},
    journal = {MNRAS},
    volume = {548},
    number = {1},
    pages = {stag605},
    year = {2026},
    month = {05},
    issn = {0035-8711},
    doi = {10.1093/mnras/stag605},
    url = {https://doi.org/10.1093/mnras/stag605}
}

@article{Kunert2024,
  title = {Impact of gravitational waveform model systematics on the measurement of the Hubble constant},
  author = {Kunert, Nina and Gair, Jonathan and Pang, Peter T. H. and Dietrich, Tim},
  journal = {Phys. Rev. D},
  volume = {110},
  issue = {4},
  pages = {043520},
  numpages = {8},
  year = {2024},
  month = {Aug},
  publisher = {American Physical Society},
  doi = {10.1103/PhysRevD.110.043520},
  url = {https://link.aps.org/doi/10.1103/PhysRevD.110.043520}
}

@ARTICLE{Hanselman2025,
  title = "Gravitational-wave dark siren cosmology systematics from galaxy weighting",
  author = "Hanselman, A. G. and Vijaykumar, A. and Fishbach, M. and Holz, D.",
  journal = "ApJ",
  fjournal = "The Astrophysical Journal",
  pages = "9",
  volume = "979",
  year = "2025",
  month = "January",
  doi = "10.3847/1538-4357/ad9393",
  url = "https://doi.org/10.3847/1538-4357/ad9393"
}

@article{Ferri2025,
  title = {A robust cosmic standard ruler from the cross-correlations of galaxies and dark sirens},
  volume = {2025},
  ISSN = {1475-7516},
  url = {http://dx.doi.org/10.1088/1475-7516/2025/04/008},
  DOI = {10.1088/1475-7516/2025/04/008},
  number = {04},
  fjournal = {Journal of Cosmology and Astroparticle Physics},
  journal = {JCAP},
  publisher = {IOP Publishing},
  author = {Ferri,  João and Tashiro,  Ian L. and Abramo,  L.R. and others},
  year = {2025},
  month = Apr,
  pages = {008}
}

@article{Mukherjee2024,
  title = {Cross-correlating Dark Sirens and Galaxies: Constraints on H$_0$ from GWTC-3 of LIGO–Virgo–KAGRA},
  volume = {975},
  ISSN = {1538-4357},
  url = {http://dx.doi.org/10.3847/1538-4357/ad7d90},
  DOI = {10.3847/1538-4357/ad7d90},
  number = {2},
  journal = {ApJ},
  publisher = {American Astronomical Society},
  author = {Mukherjee,  Suvodip and Krolewski,  Alex and Wandelt,  Benjamin D. and Silk,  Joseph},
  year = {2024},
  month = Nov,
  pages = {189}
}

@article{Pedregosa2011,
  author = {Pedregosa, Fabian and Varoquaux, Ga{\"e}l
    and Gramfort, Alexandre and others},
  title = {Scikit-learn: Machine Learning in Python},
  journal = {Journal of Machine Learning Research},
  volume = {12},
  pages = {2825--2830},
  year = {2011}
}

@article{mukherjee2021accurate,
  title = {Accurate precision cosmology with redshift unknown gravitational wave sources},
  author = {Mukherjee, Suvodip and Wandelt, Benjamin D. and Nissanke, Samaya M. and Silvestri, Alessandra},
  journal = {Phys. Rev. D},
  volume = {103},
  issue = {4},
  pages = {043520},
  numpages = {15},
  year = {2021},
  month = {Feb},
  publisher = {American Physical Society},
  doi = {10.1103/PhysRevD.103.043520},
  url = {https://link.aps.org/doi/10.1103/PhysRevD.103.043520}
}

@ARTICLE{dey2019,
       author = {{Dey}, Arjun and {Schlegel}, David J. and {Lang}, Dustin and others},
        title = "{Overview of the DESI Legacy Imaging Surveys}",
      journal = {AJ},
         year = 2019,
        month = may,
       volume = {157},
       number = {5},
          eid = {168},
        pages = {168},
          doi = {10.3847/1538-3881/ab089d},
       adsurl = {https://ui.adsabs.harvard.edu/abs/2019AJ....157..168D}
}

@article{Siudek2024,
	author = {{Siudek, M.} and {Pucha, R.} and {Mezcua, M.} and others},
	title = {Value-added catalog of physical properties for more than 1.3 million galaxies from the DESI survey},
	DOI= "10.1051/0004-6361/202451761",
	url= "https://doi.org/10.1051/0004-6361/202451761",
	journal = {A\&A},
	year = 2024,
	volume = 691,
	pages = "A308",
}

@article{Boquien2019,
	author = {{Boquien, M.} and {Burgarella, D.} and {Roehlly, Y.} and others},
	title = {CIGALE: a python Code Investigating GALaxy Emission},
	DOI= "10.1051/0004-6361/201834156",
	url= "https://doi.org/10.1051/0004-6361/201834156",
	journal = {A\&A},
	year = 2019,
	volume = 622,
	pages = "A103",
}

@article{DESI_DR1,
author = {DESI Collaboration},
title = "{Data Release 1 of the Dark Energy Spectroscopic Instrument}",
journal = {arXiv e-prints},
year = {2025},
month = {April},
eprint = {2503.14745},
eid = {arXiv:2503.14745},
archivePrefix = {arXiv},
primaryClass = {astro-ph.CO},
adsurl = {https://doi.org/10.48550/arXiv.2503.14745}
}

@ARTICLE{Alfradique2025,
  title = "Systematic bias in dark siren statistical methods and its impact on Hubble constant measurement",
  author = "Alfradique, V. and Bom, C. R. and Castro, T.",
  journal = "Phys. Rev. D",
  volume = "112",
  pages = "063561",
  year = "2025",
  month = "September",
  fjournal = "Physical Review D",
  doi = "10.1103/vd36-3mys",
  url = " https://doi.org/10.1103/vd36-3mys"
}

@ARTICLE{bpop,
  title = {Isolated or dynamical? Tracing black hole binary formation through the population of gravitational-wave sources},
  author = {Arca Sedda, Manuel and Paiella, Lavinia and Ugolini, Cristiano and others},
  journal = {Phys. Rev. D},
  volume = {114},
  issue = {8},
  pages = {083037},
  numpages = {36},
  year = {2026},
  month = {Oct},
  publisher = {American Physical Society},
  doi = {10.1103/d99y-nq93},
  url = {https://link.aps.org/doi/10.1103/d99y-nq93}
}

@ARTICLE{2020MNRAS.495.1841A,
       author = {{Artale}, M. Celeste and {Bouffanais}, Yann and {Mapelli}, Michela and others},
        title = "{An astrophysically motivated ranking criterion for low-latency electromagnetic follow-up of gravitational wave events}",
       journal = {MNRAS},
          year = 2020,
        month = jun,
       volume = {495},
       number = {2},
        pages = {1841-1852},
          doi = {10.1093/mnras/staa1252},
       adsurl = {https://ui.adsabs.harvard.edu/abs/2020MNRAS.495.1841A}
}

@article{LorenzoMedina2025,
  title = {A physically modelled selection function for compact binary mergers in the LIGO-Virgo O3 run and beyond},
  volume = {42},
  ISSN = {1361-6382},
  url = {http://dx.doi.org/10.1088/1361-6382/ad9c0e},
  DOI = {10.1088/1361-6382/ad9c0e},
  number = {4},
  fjournal = {Classical and Quantum Gravity},
  journal = {Class. Quantum Grav.},
  publisher = {IOP Publishing},
  author = {Lorenzo-Medina,  Ana and Dent,  Thomas},
  year = {2025},
  month = Jan,
  pages = {045008}
}

@Inbook{Vitale2020,
author="Vitale, Salvatore
and Gerosa, Davide
and Farr, Will M.
and Taylor, Stephen R.",
editor="Bambi, Cosimo
and Katsanevas, Stavros
and Kokkotas, Konstantinos D.",
title="Inferring the Properties of a Population of Compact Binaries in Presence of Selection Effects",
bookTitle="Handbook of Gravitational Wave Astronomy",
year="2020",
publisher="Springer Singapore",
address="Singapore",
pages="1--60",
doi="10.1007/978-981-15-4702-7_45-1",
url="https://doi.org/10.1007/978-981-15-4702-7_45-1"
}

@article{Gair2023,
  title={The hitchhiker’s guide to the galaxy catalog approach for dark siren gravitational-wave cosmology},
  author={Gair, Jonathan R and Ghosh, Archisman and Gray, Rachel and others},
  journal={ApJ},
  volume={166},
  number={1},
  pages={22},
  year={2023},
  publisher={IOP Publishing},
  doi="10.3847/1538-3881/acca78",
  url="https://doi.org/10.3847/1538-3881/acca78"
}

@article{Mandel2019,
    author = {Mandel, Ilya and Farr, Will M and Gair, Jonathan R},
    title = {Extracting distribution parameters from multiple uncertain observations with selection biases},
    journal = {MNRAS},
    volume = {486},
    number = {1},
    pages = {1086-1093},
    year = {2019},
    month = {06},
    issn = {0035-8711},
    doi = {10.1093/mnras/stz896},
    url = {https://doi.org/10.1093/mnras/stz896}
}

@article{PhysRevD.105.023523,
  title = {Measuring the Hubble constant with black sirens},
  author = {Leandro, Hebertt and Marra, Valerio and Sturani, Riccardo},
  journal = {Phys. Rev. D},
  volume = {105},
  issue = {2},
  pages = {023523},
  numpages = {12},
  year = {2022},
  month = {Jan},
  publisher = {American Physical Society},
  doi = {10.1103/PhysRevD.105.023523},
  url = {https://link.aps.org/doi/10.1103/PhysRevD.105.023523}
}

@ARTICLE{Essick2024,
  title = "Ensuring Consistency between Noise and Detection in Hierarchical Bayesian Inference",
  author = "Essick, R. and Fishbach, M.",
  journal = "ApJ",
  volume = "962",
  pages = "169",
  year = "2024",
  month = "February",
  fjournal = "The Astrophysical Journal",
  doi = "10.3847/1538-4357/ad1604",
  url = "https://doi.org/10.3847/1538-4357/ad1604"
}

@ARTICLE{Mastrogiovanni2023,
  title = "Joint population and cosmological properties inference with gravitational waves standard sirens and galaxy surveys",
  author = "Mastrogiovanni, S. and Laghi, D. and Gray, R. and et al.",
  journal = "Phys.\ Rev. D",
  volume = "108",
  pages = "042002",
  year = "2023",
  month = "August",
  publisher = "American Physical Society",
  doi = "10.1103/PhysRevD.108.042002",
  url = "https://doi.org/10.1103/PhysRevD.108.042002"
}

@ARTICLE{Perna2024,
  title = "Investigating the impact of galaxies' compact binary hosting probability for gravitational-wave cosmology",
  author = "Perna, G. and Mastrogiovanni, S. and Ricciardone, A.",
  fjournal = "Astronomy & Astrophysics",
  journal = "A\&A",
  volume = "698",
  pages = "A128",
  year = "2025",
  month = "June",
  doi = "10.1051/0004-6361/202450840",
  url = "https://doi.org/10.1051/0004-6361/202450840"
}

@article{Tong2025,
    author = {Tong, H. and Fishbach, M. and Thrane, E.},
    title = {Spinning Spectral Sirens: Robust Cosmological Measurement Using Mass–Spin Correlations in the Binary Black Hole Population},
    fjournal = {The Astrophysical Journal},
    journal = {ApJ},
    volume = {985},
    pages = {220},
    year = {2025},
    month = {May},
    doi = {10.3847/1538-4357/adcec5},
    url = {https://doi.org/10.3847/1538-4357/adcec5},
}

@article{Ezquiaga2022,
  title = {Spectral Sirens: Cosmology from the Full Mass Distribution of Compact Binaries},
  author = {Ezquiaga, Jose Mar\'{\i}a and Holz, Daniel E.},
  journal = {Phys. Rev. Lett.},
  volume = {129},
  issue = {6},
  pages = {061102},
  numpages = {6},
  year = {2022},
  month = {Aug},
  publisher = {American Physical Society},
  doi = {10.1103/PhysRevLett.129.061102},
  url = {https://link.aps.org/doi/10.1103/PhysRevLett.129.061102}
}

@article{Ezquiaga2021,
  title = {Hearing gravity from the cosmos: GWTC-2 probes general relativity at cosmological scales},
  volume = {822},
  ISSN = {0370-2693},
  url = {http://dx.doi.org/10.1016/j.physletb.2021.136665},
  DOI = {10.1016/j.physletb.2021.136665},
  fjournal = {Physics Letters B},
  journal = {Phys. Lett. B},
  publisher = {Elsevier BV},
  author = {Ezquiaga,  Jose María},
  year = {2021},
  month = Nov,
  pages = {136665}
}

@ARTICLE{Borghi2024,
  title = "Cosmology and Astrophysics with Standard Sirens and Galaxy Catalogs in View of Future Gravitational Wave Observations",
  author = "Borghi, N. and Mancarella, M. and Moresco, M. and et al.",
  journal = "ApJ",
  volume = "964",
  pages = "191",
  year = "2024",
  month = "March",
  fjournal = "The Astrophysical Journal",
  doi = "10.3847/1538-4357/ad20eb",
  url = "https://doi.org/10.3847/1538-4357/ad20eb"
}

@ARTICLE{schutz,
   author = {{Schutz}, B.~F.},
    title = "{Determining the Hubble constant from gravitational wave observations}",
  journal = {Nature},
     year = 1986,
    month = sep,
   volume = 323,
    pages = {310},
      doi = {10.1038/323310a0},
   adsurl = {http://adsabs.harvard.edu/abs/1986Natur.323..310S}
}

@ARTICLE{gwtc3_population,
  title = {Population of Merging Compact Binaries Inferred Using Gravitational Waves through GWTC-3},
  author = {Abbott, B. P. and others},
  collaboration = {LIGO Scientific Collaboration, Virgo Collaboration, and KAGRA Collaboration},
  journal = {Phys. Rev. X},
  volume = {13},
  issue = {1},
  pages = {011048},
  numpages = {75},
  year = {2023},
  month = {Mar},
  publisher = {American Physical Society},
  doi = {10.1103/PhysRevX.13.011048},
  url = {https://link.aps.org/doi/10.1103/PhysRevX.13.011048}
}

@article{GW150914,
  title = {Observation of Gravitational Waves from a Binary Black Hole Merger},
  author = {Abbott, B. P. and others},
  collaboration = {LIGO Scientific Collaboration and Virgo Collaboration},
  journal = {Phys. Rev. Lett.},
  volume = {116},
  issue = {6},
  pages = {061102},
  numpages = {16},
  year = {2016},
  month = {Feb},
  publisher = {American Physical Society},
  doi = {10.1103/PhysRevLett.116.061102},
  url = {https://link.aps.org/doi/10.1103/PhysRevLett.116.061102}
}

@article{Gray2020,
    author = {Gray, R and {Maga{\~n}a Hernandez}, I. and Qi, H. and et al.},
    title = "{Cosmological inference using gravitational wave standard sirens:
A mock data analysis}",
    fjournal = {Physical Review D},
    journal = {Phys. Rev. D},
    pages = {122001},
    year = {2020},
    month = {June},
    volume = {101},
    doi = {10.1103/PhysRevD.101.122001},
    url = {https://doi.org/10.1103/PhysRevD.101.122001}
}

@ARTICLE{VanWyngarden2025,
  title = {How Low Can You Go: Constraining the Effects of Catalog Incompleteness on Dark Siren Cosmology},  
  author = {VanWyngarden, M. and Fishbach, M. and Vijaykumar, A. and others},
  journal = {arXiv e-prints},
  year = {2025},
  volume = {arXiv:2511.04786},
  pages = {},
  month = {May},
  eprint = {2511.04786},
  eid = {arXiv:2511.04786},
  archivePrefix = {arXiv},
  primaryClass = {astro-ph.GA},
  adsurl = {
https://doi.org/10.48550/arXiv.2511.04786}
}

@ARTICLE{Cross2025,
  title = {Dark sirens and the impact of redshift precision},
  author = {Cross-Parkin, M. L. and Howlett, C. and Davis, T. M. and others},
  year = {2025},
  volume={42}, 
  DOI={10.1017/pasa.2025.10111}, 
  url = {https://doi.org/10.1017/pasa.2025.10111},
  fjournal={Publications of the Astronomical Society of Australia}, 
  journal = {PASA},
  year={2025}, 
  pages={e149}
}

@ARTICLE{gwtc5_cosmo,
  title = {GWTC-5.0: Constraints on the Cosmic Expansion Rate and Modified Gravitational-wave Propagation},
  collaboration = {LIGO Scientific Collaboration, Virgo Collaboration, and KAGRA Collaboration},
  journal = {arXiv e-prints},
  year = {2026},
  volume = {arXiv:2605.27227},
  pages = {},
  month = {May},
  eprint = {2605.27227},
  eid = {arXiv:2605.27227},
  archivePrefix = {arXiv},
  primaryClass = {astro-ph.GA},
  adsurl = {https://doi.org/10.48550/arXiv.2605.27227}
}

@article{riess2021,
   title={Cosmic Distances Calibrated to 1\% Precision with Gaia EDR3 Parallaxes and Hubble Space Telescope Photometry of 75 Milky Way Cepheids Confirm Tension with $\Lambda$CDM},
   volume={908},
   ISSN={2041-8213},
   url={http://dx.doi.org/10.3847/2041-8213/abdbaf},
   DOI={10.3847/2041-8213/abdbaf},
   number={1},
   fjournal={The Astrophysical Journal},
   journal={ApJ},
   publisher={American Astronomical Society},
   author={Riess, Adam G. and Casertano, Stefano and Yuan, Wenlong and others},
   year={2021},
   month={Feb},
   pages={L6}
}

@ARTICLE{Breuval2024,
  title = "Small Magellanic Cloud Cepheids Observed with the Hubble Space Telescope Provide a New Anchor for the SH0ES Distance Ladder",
  author = "Breuval, L. and Riess, A. G. and Casertano, S. and et al.",
  journal = "ApJ",
  volume = "973",
  pages = "30",
  year = "2024",
  month = "September",
  fjournal = "The Astrophysical Journal",
  doi = "10.3847/1538-4357/ad630e",
  url = "https://doi.org/10.3847/1538-4357/ad630e"
}

@article{Zhu2023,
  title = {The Dark Side of Using Dark Sirens to Constrain the Hubble–Lemaître Constant},
  author = {Zhu, Liang-Gui and Chen, Xian},
  volume = {948},
  ISSN = {1538-4357},
  url = {http://dx.doi.org/10.3847/1538-4357/acc24b},
  DOI = {10.3847/1538-4357/acc24b},
  number = {1},
  journal = {ApJ},
  publisher = {American Astronomical Society},
  year = {2023},
  month = may,
  pages = {26}
}

@article{SoaresSantos2019,
  title = {First Measurement of the Hubble Constant from a Dark Standard Siren using the Dark Energy Survey Galaxies and the LIGO/Virgo Binary–Black-hole Merger GW170814},
  volume = {876},
  ISSN = {2041-8213},
  url = {http://dx.doi.org/10.3847/2041-8213/ab14f1},
  DOI = {10.3847/2041-8213/ab14f1},
  number = {1},
  journal = {ApJL},
  publisher = {American Astronomical Society},
  author = {Soares-Santos,  M. and Palmese,  A. and others},
  year = {2019},
  month = Apr,
  pages = {L7}
}

@article{pedrotti2025cosmology,
  title={Cosmology with the angular cross-correlation of gravitational-wave and galaxy catalogs: forecasts for next-generation interferometers and the Euclid survey},
  author={Pedrotti, Alessandro and Mancarella, Michele and Bel, Julien and Gerosa, Davide},
  journal = {arXiv e-prints},
  eprint = {2504.10482},
  eid = {arXiv:2504.10482},
  year={2025},
  adsurl = {https://doi.org/10.48550/arXiv.2504.10482}
}

@article{evans2021horizon,
  title={A horizon study for cosmic explorer: science, observatories, and community},
  author={Evans, Matthew and Adhikari, Rana X and Afle, Chaitanya and others},
  journal={arXiv preprint arXiv:2109.09882},
  year={2021}
}

@misc{abernathy2011einstein,
  title={Einstein gravitational wave Telescope conceptual design study},
  author={Abernathy, Matt and Acernese, F and Ajith, P and others},
  year={2011},
  publisher={EGO}
}

@article{Madau_2014,
   title={Cosmic Star-Formation History},
   volume={52},
   number={1},
   fjournal={Annual Review of Astronomy and Astrophysics},
   journal={Annu. Rev. Astron. Astrophys.},
   publisher={American Astronomical Society},
   author={Madau, Piero \& Dickinson, Mark},
   year={2014},
   month={August},
   pages={71},
   DOI={10.1146/annurev-astro-081811-125615},
   url={https://doi.org/10.1146/annurev-astro-081811-125615},
}

@article{palmese2021ligo,
  title={Do LIGO/Virgo black hole mergers produce AGN flares? The case of GW190521 and prospects for reaching a confident association},
  author={Palmese, Antonella and Fishbach, Maya and Burke, Colin J and others},
  fjournal={The Astrophysical Journal Letters},
  journal={ApJL},
  volume={914},
  number={2},
  pages={L34},
  year={2021},
  publisher={The American Astronomical Society},
  doi = {10.3847/2041-8213/ac0883},
  url = {https://doi.org/10.3847/2041-8213/ac0883}
}

@article{Hirschmann2014,
   author={Hirschmann, M. and Dolag, K. and Saro, A. and others},
   title={Cosmological simulations of black hole growth: AGN luminosities and downsizing},
   volume={442},
   pages={2304–2324},
   url={https://doi.org/10.1093/mnras/stu1023},
   DOI={10.1093/mnras/stu1023},
   fjournal={Monthly Notices of the Royal Astronomical Society},
   journal={MNRAS},
   year={2014},
   month={June}
}

@article{Bruzual2003,
author = {Bruzual, G. and Charlot, S.},
    title = {Stellar population synthesis at the resolution of 2003},
    fjournal = {Monthly Notices of the Royal Astronomical Society},
    journal={MNRAS},
    volume = {344},
    number = {4},
    pages = {1000-1028},
    year = {2003},
    month = {10},
    issn = {0035-8711},
    doi = {10.1046/j.1365-8711.2003.06897.x},
    url = {https://doi.org/10.1046/j.1365-8711.2003.06897.x}
}

@ARTICLE{bayestar,
  title = "Rapid Bayesian position reconstruction for gravitational-wave transients",
  author = "Singer, Leo P. and Price, Larry R.",
  journal = "Phys.\ Rev. D",
  volume = "93",
  issue = "2",
  pages = "024013",
  numpages = "22",
  year = "2016",
  month = "Jan",
  publisher = "American Physical Society",
  doi = "10.1103/PhysRevD.93.024013",
  url = "https://link.aps.org/doi/10.1103/PhysRevD.93.024013"
}

@article{Ragagnin2017,
   author={Ragagnin, A. and Dolag, K. and Biffi, V. and others},
   title={A web portal for hydrodynamical, cosmological simulations},
   volume={20},
   pages={52-67},
   url={https://doi.org/10.1016/j.ascom.2017.05.001},
   DOI={10.1016/j.ascom.2017.05.001},
   fjournal={Astronomy and Computing},
   journal={Astron. Comput.},
   year={2017},
   month={July}
}

@article{Abbott_2021,
doi = {10.3847/2041-8213/abe949},
url = {https://doi.org/10.3847/2041-8213/abe949},
year = {2021},
month = {may},
publisher = {The American Astronomical Society},
volume = {913},
number = {1},
pages = {L7},
author = {LIGO Scientific Collaboration and the Virgo Collaboration},
title = {Population Properties of Compact Objects from the Second LIGO–Virgo Gravitational-Wave Transient Catalog},
journal = {ApJL}
}

\end{document}